\documentclass[10pt,aps,prd,twocolumn,showpacs,amsmath,amssymb,nofootinbib,eqsecnum,preprintnumbers,superscriptaddress]{revtex4-2}
\usepackage[utf8]{inputenc}
\usepackage{enumerate}  
\usepackage{amsmath,amssymb,amsthm}
\usepackage{mathrsfs}
\usepackage{stmaryrd}
\usepackage{bm}
\usepackage{physics}
\usepackage{graphicx}
\usepackage{dcolumn}
\usepackage{booktabs}
\usepackage{enumitem}
\usepackage{comment}
\usepackage[normalem]{ulem}
\usepackage[dvipsnames]{xcolor}
\usepackage{url}
\usepackage[colorlinks=true,linkcolor=blue!50!black,citecolor=blue!50!black,urlcolor=blue!50!black]{hyperref}

\newcommand{\be}{\begin{equation}}
\newcommand{\ee}{\end{equation}}
\newcommand{\ba}{\begin{eqnarray}}
\newcommand{\ea}{\end{eqnarray}}
\newcommand{\beq}{\begin{equation}}
\newcommand{\eeq}{\end{equation}}
\newcommand{\beqa}{\begin{eqnarray}}
\newcommand{\eeqa}{\end{eqnarray}}

\providecommand{\owedge}{\mathbin{\varowedge}}

\newtheorem{definition}{Definition}
\newtheorem{theorem}{Theorem}
\newtheorem{proposition}{Proposition}
\newtheorem{lemma}{Lemma}
\newtheorem{innerrelemma}{Lemma}
\newenvironment{relemma}[1]
  {\renewcommand\theinnerrelemma{\ref{#1}}\innerrelemma}
  {\endinnerrelemma}
\newtheorem{corollary}{Corollary}
\theoremstyle{remark}

\begin{document}

\title{Conformal generalized Killing tensors from screen transport}

\author{Cynthia Arias}

\email{cynthia.arias@matfyz.cuni.cz}

\author{David Kop\v{c}an}

\email{david.kopcan564@student.cuni.cz}

\author{David Kubiz\v{n}\'ak}

\email{david.kubiznak@matfyz.cuni.cz}

\author{Marek Mili\v{c}ka}

\email{marek.milicka@gmail.com}

\affiliation{Institute of Theoretical Physics, Faculty of Mathematics and Physics,
Charles University, Prague, V Hole{\v s}ovi{\v c}k{\' a}ch 2, 180 00 Prague 8, Czech Republic}

\date{\today}

\begin{abstract}
Along a null geodesic, the conformally invariant notion of parallel transport for tensors with free indices is screen transport, i.e., parallel transport modulo the tangent direction. This leads to a notion of conformal generalized Killing tensors. We classify all rank-four conformal generalized Killing tensors that give rise to screen-transported rank-two tensors and show that the symmetric and antisymmetric parts of the transported tensor are always carried by Riemann-type and skew-type tensors, respectively. A Riemann-type tensor further splits into a conformal Killing tensor and a Weyl-type tensor, a natural generalization of the valence-4 Killing spinor to arbitrary dimensions.
The Riemann-type/skew-type tensors arise, in particular, as symmetrized/antisymmetrized products of conformal Killing–Yano tensors. As an application, we discuss the resulting conserved quantities along null geodesics, including polarization, and show that they yield constants of motion for massless spinning particles, linear and quadratic in spin, which persist at leading order under the spin Hall dynamics. Ordinary generalized Killing tensors of the same types play the analogous role for massive spinning particles.
\end{abstract}

\maketitle

\section{Introduction}

Hidden symmetries encoded in Killing tensors and Killing--Yano forms underlie the integrability of geodesic motion and the separability of field equations in rotating black hole spacetimes \cite{Cariglia:2014ysa, LivRev}. Killing tensors produce conserved 
\emph{scalars} 
along geodesics. Many applications, however, need conserved or parallel-propagated objects with free indices: parallel frames for tidal physics \cite{marck1983solution, CFK}, polarization transport for light \cite{WalkerPenrose, connors1980polarization,  marck1983parallel, Kubiznak:2008zs}, and spin evolution of extended bodies \cite{Rudiger1981,Rudiger1983} (see also the recent works~\cite{Skoupy:2024uan, Witzany:2026eqc} and, for massless particles, \cite{SpinHall,AGO}). This motivates \emph{generalized Killing tensors} (GKTs) \cite{collinson2000generalized, GKT}.
For rank-four tensors $Q$ with two velocity slots, the object
\begin{equation}\label{eq:F}
F_{bd}=Q_{abcd}\,u^au^c
\end{equation}
is parallel transported along every geodesic with tangent $u$, provided $Q$ obeys
the {\em GKT equation}
\begin{equation}\label{eq:GKT}
\nabla_{(e}Q_{a|b|c)d}=0\,.
\end{equation}

Specializing to \textit{null} geodesics, one expects, just as for Killing versus conformal Killing tensors, a less restrictive equation, a broader class of objects, and a conformally invariant formulation. The key question is what ``transported'' should mean. Null geodesics are conformally invariant, but exact parallel transport along them is not: under a conformal scaling of the metric,  
a parallel tensor with free indices acquires terms along the tangent $l$. 
The conformally invariant notion is transport on the \emph{screen}, %
i.e., {\em parallel transport modulo $l$}. This structure underlies the conformal covariance of the shear and twist of null congruences \cite{Sachs,Perlick} and the conformal invariance of polarization transport in geometric optics. 
It is also what {\em conformal Killing--Yano} (CKY) forms naturally produce [see Eq.~\eqref{eq:Ltransport}]. 

In this paper, we take screen transport as the defining principle and ask: 
Which tensor fields $Q_{abcd}$ have null projections
\be \label{Fnull}
F_{bd}=Q_{abcd}l^a l^c\, 
\ee 
that are screen tensors transported modulo $l$ along every null geodesic?\footnote{As in \cite{GKT}, we restrict ourselves to rank-four tensors $Q$ with two velocity slots. This is the smallest case quadratic in $l$ in which the null projection is a matrix on the screen: its eigenvalues give several conserved quantities rather than a single norm, and it can be contracted with the spin tensor $S^{ab}$, giving invariants linear and quadratic in spin. It is also the natural extension of conformal Killing tensors, which appear as its trace. Tensors of higher rank or with more velocity slots can be treated along the same lines, but we do not pursue this here.}
As we shall show, the complete answer is given by three first-order equations, Eqs.~\eqref{eq:weyleq}, \eqref{eq:riemeq}, and \eqref{skeweq}, defining \emph{Weyl-type}, \emph{Riemann-type}, and \emph{skew-type conformal GKTs}. 

We proceed as follows. In Sec.~\ref{sec:prelim}, we review conformal transformations, CKY forms, the definition of the screen, and the associated transport.
In Sec.~\ref{sec:fieldeq}, we prove the central theorem: screen
transport along all null geodesics is equivalent to a first-order field
equation. We also show that the symmetric and antisymmetric parts of
the transported tensor can be treated separately.
Sec.~\ref{sec:types} introduces the tensors carrying these two parts:
the symmetric part corresponds to 
Riemann-type tensors, which decompose
uniquely into a Weyl-type tensor and a conformal Killing
tensor, and the antisymmetric part is described by skew-type tensors;
Appendix~\ref{app:skew} shows that this classification is complete.\footnote{Some of these tensors have appeared before, introduced from different points
of view \cite{KMW92,BCK97,Kress97,HoweLindstrom}; in particular,
the Weyl-type equation appeared in four dimensions in~\cite{KMW92}, and
is a special case of the one proposed by Kress \cite{Kress97}. We discuss the relation to earlier work and what is new here in Sec.~\ref{sec:earlier}.}
Sec.~\ref{sec:props} discusses the basic properties of these objects, such as conformal invariance and the CKY ``square property'', and provides examples in conformal-to-Kerr--NUT--(A)dS spacetimes.
Sec.~\ref{sec:4d} connects to spinors,
showing that in four dimensions, the Weyl-type tensors correspond to the
valence-4 Killing spinors, as first noted in~\cite{KMW92}; they thus provide a natural higher-dimensional generalization of such spinors.
Finally, we explore the resulting conserved quantities along null
geodesics in Sec.~\ref{sec:conserved} and for spinning particles,
both massless and massive, in Sec.~\ref{sec:spin}. We conclude in Sec.~\ref{sec:discussion}.

In what follows, $D\ge4$ denotes the number of spacetime dimensions, and the metric has signature $(-,+,\dots,+)$. Round brackets denote weight-one symmetrization, and vertical bars exclude indices from it. Square brackets denote weight-one antisymmetrization, and a subscript $(bd)$ or $[bd]$ on a bracket denotes symmetrization or antisymmetrization over $b,d$. For a $p$-form $\omega$, $X\cdot\omega$ is the interior product with a vector $X$. In $Q_{abcd}$ the slots $a,c$ are contracted with the velocity and $b,d$ are free. A tensor is \emph{pure trace} if it is a sum of terms, each containing an explicit metric factor, or equivalently, if its totally trace-free part vanishes. A tensor $Q_{abcd}$ has \emph{Riemann symmetries} if $Q_{abcd}=-Q_{bacd}=-Q_{abdc}=Q_{cdab}$ (the first Bianchi identity is not assumed), and \emph{Weyl symmetries} if, in addition, it is trace-free, $Q^a{}_{bad}=0$.

\section{Preliminaries}
\label{sec:prelim}

\subsection{Conformal transformations and CKY forms}\label{sec:CKY}

Consider the following conformal transformation: 
\be\label{ghat} 
\hat g=\frac{1}{\Omega^{2}}g=e^{2\sigma}g\,,\quad  \sigma=-\ln\Omega\,.
\ee 
The Levi-Civita connections of $g$ and $\hat g$ are related by
\begin{equation}\label{eq:christoffel}
\hat\Gamma^f{}_{ab}=\Gamma^f{}_{ab}+\delta^f_a\sigma_b+\delta^f_b\sigma_a-g_{ab}\sigma^f\,,
\end{equation}
where $\sigma_a = \nabla_a \sigma$.

A CKY $p$-form $k$ obeys~\cite{LivRev}
\begin{equation}\label{eq:CKY}
\nabla_Xk=X\wedge\xi+X\cdot\kappa
\end{equation}
for every vector $X$. The forms $\xi$ and $\kappa$ are uniquely determined by $k$: taking the divergence and the exterior derivative of Eq.~\eqref{eq:CKY} gives
\begin{equation}\label{eq:xikappa}
\xi=\frac{\nabla\cdot k}{D-p+1}\,,\qquad\kappa=\frac{dk}{p+1}\,.
\end{equation}
{\em Killing--Yano} (KY) forms have $\xi=0$, and {\em closed CKY} forms have $\kappa=0$. 
The Hodge dual of a KY form is a closed CKY form and vice versa~\cite{LivRev}.

The CKY equation is conformally invariant: if $k$ is CKY for $g$, then $\hat k=\Omega^{-(p+1)}k$ (indices down) satisfies the CKY equation with respect to the Levi-Civita connection $\hat\nabla$ of $\hat g$. 

\subsection{Null geodesics and the screen}

Null geodesics are conformally invariant up to reparametrization.
Namely, if $l$ is tangent to an {\em affinely parametrized} null geodesic, 
$l^2=0$, and
\be 
l^a\nabla_al^b=0\,,
\ee 
then $\hat l^a=\Omega^2l^a$ is affinely parametrized for $\hat g$ defined in \eqref{ghat}.
Indeed, we find $\hat l^a\hat\nabla_a\hat l^b=0$, or equivalently $l^a\hat\nabla_al^b=-2(l^a\hat \nabla_a\ln\Omega)\,l^b$; the extra term is proportional to $l$ and is absorbed by the reparametrization.\footnote{In contrast, a unit vector $v$ with $v\cdot l = 0$ that is parallel for $g$ satisfies, after the norm-preserving rescaling $\hat v=\Omega v$, $\hat l^a\hat\nabla_a\hat v^b=-\Omega^3(v^a\hat \nabla_a\ln\Omega)\,l^b$, a term along $l$ that no rescaling removes.}

The geometry transverse to a null ray is usually described using an auxiliary null vector field $n$ along the ray, normalized by $l\cdot n=-1$ \cite{Sachs,Wald,Perlick}. The $(D-2)$-dimensional spacelike subspace $S_n$ orthogonal to both $l$ and $n$, often called the screen relative to $n$ in the optics literature \cite{Sachs,Perlick}, has the projector
\begin{equation}\label{eq:screenproj}
P^a{}_b=\delta^a_b+l^an_b+n^al_b \,,\quad P^a{}_bl^b=P^a{}_bn^b=0\,.
\end{equation}
In $D=4$, $S_n$ is spanned by the real and imaginary parts of $m$ for a complex null tetrad $(l,n,m,\bar m)$. The choice of $n$ is not unique: under a null rotation about $l$, $n\to n+v+\frac12(v\cdot v)\,l$ with $v\in S_n$, every screen vector $e$ changes by a multiple of $l$, $e\to e+(v\cdot e)\,l$. Quantities independent of this choice are therefore naturally defined on the quotient $S=l^\perp/l$ (cf.~\cite{Wald}), the space of vectors orthogonal to $l$ with vectors differing by a multiple of $l$ identified. We reserve the term \emph{screen} for this quotient. Each $S_n$ is a representative of it: the quotient map $l^\perp\to S$ restricts to an isomorphism $S_n\to S$, and different choices of $n$ give different representatives of the same space. This quotient is how the optical scalars of a null congruence acquire their invariant meaning \cite{Sachs, Perlick}. A tensor $F_{bd}$ with
\be 
l^bF_{bd}=0=F_{bd}l^d\,
\ee 
defines a {\em screen tensor}, independently of representatives.

Note that the auxiliary vector $n$ is used only in computations: all definitions and conserved quantities below are independent of it. In particular, unlike in the geometry of null hypersurfaces~\cite{DuggalBejancu}, no choice of a screen distribution is needed. 

\subsection{Transport on the screen}
\label{sec:screen}

\begin{definition}\label{def:screentensor}
A screen tensor $F_{bd}$ along an affinely parametrized null geodesic is transported modulo $l$ if
\begin{equation}\label{eq:modl}
l^e\nabla_eF_{bd}=l_b\,\alpha_d+\beta_b\,l_d
\end{equation}
for some vectors $\alpha,\beta$. 
Equivalently, $P_b{}^{b'}P_d{}^{d'}\,l^e\nabla_eF_{b'd'}=0$ for any choice of $n$.
\end{definition}
The two forms agree because $\nabla_lF$ is itself orthogonal to $l$ in both slots ($F\cdot l=0$, $\nabla_ll=0$), so its only components outside $S_n$ are of the form $l_b\alpha_d+\beta_bl_d$. The same definition applies to screen tensors of any rank. 

It follows that $\alpha$ and $\beta$ have to be screen vectors, $l\cdot\alpha=0=l\cdot\beta$. Indeed, contracting Eq.~\eqref{eq:modl} with $l^b$ gives $0=(l\cdot l)\alpha_d+(l\cdot\beta)\,l_d=(l\cdot\beta)\,l_d$, and similarly for $\alpha$. 

\begin{lemma}[Conformal invariance of screen transport]\label{lem:screen}
Let $F_{bd}$ be a screen tensor along a null geodesic, and set $\hat l=\Omega^2l$, $\hat F_{bd}=\Omega^{-2}F_{bd}$ (so that $\hat F_b{}^d=F_b{}^d$). Then
\begin{equation}
\hat l^e\hat\nabla_e\hat F_{bd}=l^e\nabla_eF_{bd}+l_b\,(\sigma^cF_{cd})+(\sigma^cF_{bc})\,l_d .
\end{equation}
Hence $\hat F$ is transported modulo $\hat l$ if and only if $F$ is transported modulo $l$. Exact parallel transport, $l^e\nabla_eF_{bd}=0$, is not conformally invariant.
\end{lemma}
\begin{proof}
By Eq.~\eqref{eq:christoffel}, $\hat\nabla_eF_{bd}=\nabla_eF_{bd}-2\sigma_eF_{bd}-\sigma_bF_{ed}-\sigma_dF_{be}+g_{eb}\sigma^cF_{cd}+g_{ed}\sigma^cF_{bc}$. Contracting with $l^e$, the third and fourth terms vanish since $F\cdot l=0$, and the last two give the stated terms along $l$. The term $-2(l^e\sigma_e)F_{bd}$ is 
canceled by replacing $F$ with $\hat F$ %
under the derivative, and the overall factor $\Omega^2$ from $\hat l$ cancels against $\Omega^{-2}$.
\end{proof}

Let us give two examples.
\begin{enumerate}
\item[i)] 
In the geometric-optics approximation, the leading-order amplitude of the gauge potential $A$ is proportional to a polarization vector $f$, with $f\cdot l = 0$ and $\nabla_l f=0$. After a conformal transformation, $f$ is no longer parallel: with $\hat f=\Omega f$, $\hat l^a\hat\nabla_a\hat f^b=-\Omega^3(f^a\hat\nabla_a\ln\Omega)\,l^b$. It is, however, transported modulo $l$. This is consistent with the fact that polarization is physically defined only up to $f\to f+c\,l$, since the electromagnetic field strength $\propto~l\wedge f$ is unchanged \cite{MTW}. 
\item[ii)]  
 For a CKY 2-form $k$, the vector $L=l\cdot k$ satisfies
\begin{equation}\label{eq:Ltransport}
l\cdot L=0\,,\qquad \nabla_lL=-\,l\,(l\cdot\xi)\,,
\end{equation}
so it is transported modulo $l$ but not exactly unless $k$ is a KY tensor ($\xi = 0$). More generally, for a CKY $p$-form, $L=l\cdot k$ is a screen $(p-1)$-form with $\nabla_lL=-l\wedge(l\cdot\xi)$. Any definition of conformal GKTs that is to contain the squares of CKY forms must therefore be based on transport modulo $l$.\footnote{This is a sensible requirement: CKY forms are naturally ``square roots'' of conformal Killing tensors and should remain so, in some sense, for their generalization.}
\end{enumerate}

\section{From screen transport to field equations}
\label{sec:fieldeq}

\subsection{Conformal generalized Killing tensors}

The previous section 
concerned a given screen tensor along a single geodesic. We now ask which tensor fields $Q$ produce such tensors along all null geodesics; i.e., we require that $F_{bd}=Q_{abcd}l^al^c$, Eq.~\eqref{Fnull}, is a screen tensor transported modulo $l$ along \emph{every} null geodesic. 

The construction is based on 
the following algebraic fact (proven in Appendix~\ref{app:nullcone}).

\begin{lemma}[Null-cone lemma]\label{lem:nullcone}
Let $g$ have Lorentzian signature.
\begin{enumerate}[nosep]
\item[(i)] If a (tensor-valued) polynomial $P(l)$ vanishes for all null $l$, then
$P(l)=g(l,l)\,R(l)$ for a polynomial $R$.
\item[(ii)] Let $D\ge4$ and let $T_{bd}(l)$ be a polynomial in $l$ (further indices are allowed
and play no role). If for every null $l$ there are vectors $q(l),r(l)$ with
$T_{bd}(l)=l_b\,q_d+r_b\,l_d$, then
\begin{equation}\label{eq:nullcone2}
T_{bd}=l_b\,Q_d+R_b\,l_d+g(l,l)\,S_{bd}
\end{equation}
with $Q$, $R$, $S$ polynomial in $l$.
\end{enumerate}
\end{lemma}

Using this result, we have the following central theorem.

\begin{theorem}\label{prop:fieldeq}
Let $F_{bd}=Q_{abcd}l^al^c$, Eq.~\eqref{Fnull}. Then
\begin{enumerate}[nosep]
\item[(a)] $F$ is a screen tensor for every null $l$ if and only if
$Q_{(eac)d}=g_{(ea}\mu_{c)d}$ and $Q_{(a|b|ce)}=g_{(ac}\mu'_{e)b}$ for some tensors $\mu,\mu'$.
\item[(b)] If the condition in (a) holds and
\begin{equation}\label{eq:general}
\nabla_{(e}Q_{a|b|c)d}=g_{(ea}\,\eta_{|b|c)d}+g_{b(e}X_{ac)d}+g_{d(e}Y_{ac)b}
\end{equation}
for some tensors $\eta$, $X$, $Y$, then $F$ is transported modulo $l$ along every affinely parametrized null geodesic.
\item[(c)] Conversely, if the condition in (a) holds and $F$ is transported modulo $l$ along every affinely parametrized null geodesic, then Eq.~\eqref{eq:general} holds for some tensors $\eta$, $X$, $Y$.
\end{enumerate}
\end{theorem}

\begin{proof}
(a) $l^bF_{bd}=Q_{abcd}l^al^bl^c$ depends only on the part of $Q$ totally symmetric in its first three slots, $Q_{(abc)d}$, since all other parts drop out of the contraction with $l^al^bl^c$. It vanishes for all null $l$ if and only if the cubic $Q_{(abc)d}l^al^bl^c$ is divisible by $g(l,l)$ (Lemma~\ref{lem:nullcone}(i); the converse is immediate), i.e., $Q_{(abc)d}=g_{(ab}\mu_{c)d}$; similarly for $F\cdot l$.

(b) By (a), $F$ is a screen tensor for every null $l$, so Def.~\ref{def:screentensor} applies.
Along an affinely parametrized geodesic, $l^e\nabla_eF_{bd}=l^el^al^c\nabla_{(e}Q_{a|b|c)d}$. Contracting Eq.~\eqref{eq:general} with $l^el^al^c$ kills the $g_{(ea}$ terms and leaves Eq.~\eqref{eq:modl} with $\alpha_d=X_{acd}l^al^c$, $\beta_b=Y_{acb}l^al^c$.

(c) Through every point and in every null direction there is an affinely parametrized null geodesic. As above, transport modulo $l$ along all of them therefore means that the cubic polynomial $T_{bd}(l):=l^el^al^c\nabla_{(e}Q_{a|b|c)d}$, which equals
$\nabla_lF_{bd}$ along the geodesic with tangent $l$, satisfies $T_{bd}(l)=l_b\alpha_d+\beta_bl_d$ for every null $l$, at every point. By Lemma~\ref{lem:nullcone}(ii), $T_{bd}=l_bA_d+B_bl_d+g(l,l)\,S_{bd}$ with polynomial $A$, $B$, $S$, for every $l$, not necessarily null. Comparing the parts of degree three, we may take $A_d=X_{acd}l^al^c$, $B_b=Y_{acb}l^al^c$ and $S_{bd}=\eta_{bcd}l^c$.   This identity between cubic polynomials holds for every $l$. Both $\nabla_{(e}Q_{a|b|c)d}$ and the right-hand side of Eq.~\eqref{eq:general} are symmetric in $(e,a,c)$, and a tensor symmetric in three slots is determined by its contraction with $l^el^al^c$. Hence Eq.~\eqref{eq:general} holds.
\end{proof}

In words, Eq.~\eqref{eq:general} says that in $\nabla_{(e}Q_{a|b|c)d}$ every term contains a metric factor carrying at least one of the symmetrized indices $e,a,c$, and part (c) shows that this is also necessary for screen transport.

We take the above conditions as a new definition of {\em conformal GKTs}. Of course, GKTs defined by Eq.~\eqref{eq:GKT} that satisfy the condition in (a), e.g., all those with Riemann or skew-type symmetries, form a subset of these tensors, for which the right-hand side in \eqref{eq:general} vanishes.
A few remarks are in order.
\begin{enumerate}
\item[i)]
{\em Decomposition uniqueness.} Unlike for CKY forms \eqref{eq:CKY}, the decomposition into $\eta$, $X$ and $Y$ is not unique. Apart from the antisymmetric parts of $X_{acd}$ and $Y_{acb}$ in $(a,c)$, which do not enter, Eq.~\eqref{eq:general} is invariant under the shifts
\begin{align}\label{Gauge1}
\eta_{bcd}&\to\eta_{bcd}+g_{bc}U_d+g_{dc}V_b\,,\nonumber\\
X_{acd}&\to X_{acd}-g_{ac}U_d+g_{d(a}Z_{c)}\,,\\
Y_{acb}&\to Y_{acb}-g_{ac}V_b-g_{b(a}Z_{c)}\,,\nonumber
\end{align}
with arbitrary vectors $U$, $V$, $Z$. The $Z$-terms cancel between $X$ and $Y$ because, after the symmetrization over $(e,a,c)$, $g_{b(e}g_{|d|a}Z_{c)}=g_{d(e}g_{|b|a}Z_{c)}$. For tensors with Riemann symmetries, where one may take $Y=X$ and $\eta_{bcd}=\eta_{dcb}$, preserving these properties requires $U=V$ and $Z=0$, and the freedom reduces to the single vector of Eq.~\eqref{eq:Zshift}, which can be shown to be the only redundancy. For skew-type tensors (Sec.~\ref{sec:skew}), where one may take $Y=-X$ and $\eta_{bcd}=-\eta_{dcb}$, these properties are preserved for $V=-U$ and arbitrary $Z$.

\item[ii)] {\em Previous definition.}
In~\cite{GKT}, the following definition of conformal GKTs was proposed [Eq.~(5.1) there]:
\be\label{GKTold} 
\nabla_{(e}Q_{a|b|c)d}=g_{(ea}\eta_{|b|c)d}\,,
\ee 
to guarantee {\em exact} parallel transport along null geodesics. Eq.~\eqref{eq:general} contains the additional terms $g_{b(e}X_{ac)d}$ and $g_{d(e}Y_{ac)b}$, which pair a free index with a derivative index. They are precisely what transport modulo $l$ allows. 
Moreover, 
as follows from Lemma~\ref{lem:screen} and Eq.~\eqref{eq:Ltransport}, without these additional terms, the definition is not conformally invariant, and the squares of CKY forms do not, in general, yield such objects. As we shall discuss in Sec.~\ref{sec:props}, both these drawbacks are removed by the new (more general) definition presented in this paper.  
\end{enumerate}

\subsection{Symmetries of $Q$}\label{sec:symmofQ}
In general, the transported tensor $F_{bd}$ has no symmetry in $b, d$. It is convenient to split it into its symmetric and antisymmetric parts, and this split is made by imposing a symmetry requirement on $Q$.

Pair exchange $(\sigma Q)_{abcd}\equiv Q_{cdab}$ transposes the projection, $F(\sigma Q)_{bd}=F(Q)_{db}$, for every $Q$. Hence $Q^\pm=\tfrac12(Q\pm\sigma Q)$ give exactly the symmetric and antisymmetric parts of $F$. Since $\nabla_l$ commutes with transposition, and the ``structural form''
$l_b\alpha_d+\beta_bl_d$ is invariant under $b\leftrightarrow d$ (its symmetric and antisymmetric parts are $l_b\gamma^\pm_d\pm\gamma^\pm_bl_d$ with $\gamma^\pm=\tfrac12(\alpha\pm\beta)$), $F$ is transported modulo $l$ if and only if $F_{(bd)}$ and $F_{[bd]}$ are. The two parts can therefore be treated separately. The symmetric part is carried by tensors with {\em Riemann} symmetries. The antisymmetric part corresponds to tensors that are antisymmetric in each pair and antisymmetric under pair exchange, which we call tensors of \emph{skew type}.

In Sec.~\ref{sec:types} we first introduce the Weyl type, which carries all new information in the symmetric sector, then give the full decomposition of the Riemann sector, and finally carry out the same analysis for the skew sector. Appendix~\ref{app:skew} shows that this decomposition loses no information and how the two sectors combine.
\section{Three types of conformal generalized Killing tensors}
\label{sec:types}

\subsection{Weyl-type}
\label{sec:weyl}

\begin{definition}[Weyl-type  conformal GKT]\label{def:weyl}
A tensor $W_{abcd}$ with the algebraic symmetries of the Weyl tensor,
\begin{equation}\label{eq:weylsym}
W_{abcd}=-W_{bacd}=-W_{abdc}=W_{cdab}\,,\quad W^{a}{}_{bad}=0\,,
\end{equation}
is a \emph{Weyl-type conformal generalized Killing tensor} if
\begin{eqnarray}\label{eq:weyleq}
\nabla_{(e}W_{a|b|c)d}&=&\frac{1}{D+1}\Big[g_{(ea}J_{|b|c)d}+g_{(ea}J_{|d|c)b}\nonumber\\
&&\qquad\ \  -g_{b(e}J_{ac)d}-g_{d(e}J_{ac)b}\Big]\,,\quad 
\end{eqnarray}
where $J_{bcd}=\nabla^fW_{fbcd}$ is the divergence of $W$.
\end{definition}

Let us briefly comment on the 
totally antisymmetric part. A $W$ with Riemann/Weyl symmetries (without the first Bianchi identity $W_{a[bcd]}=0$) decomposes as $W=W'+A$, where $W'$ obeys the first Bianchi identity, and $A=W_{[abcd]}$ is a 4-form. The 4-form contributes neither along null geodesics nor to the field equation: $A_{abcd}l^al^c=0$, and $\nabla_{(e}A_{a|b|c)d}=0$ because two of its slots are symmetrized. Any 4-form is thus a trivial solution: it carries no information along null geodesics, and imposing the first Bianchi identity removes this trivial part.

\begin{proposition}\label{prop:weylnull}
For $W$ with Weyl symmetries \eqref{eq:weylsym}, the following are equivalent:
\begin{enumerate}[nosep]
\item[(a)] $W$ satisfies Eq.~\eqref{eq:weyleq};
\item[(b)] $W$ satisfies Eq.~\eqref{eq:general} for some tensors $\eta,X,Y$;
\item[(c)] for every affinely parametrized null geodesic, $F_{bd}=W_{abcd}l^al^c$ is transported modulo $l$.
\end{enumerate}
Moreover, $F$ is symmetric and trace-free on the screen.
\end{proposition}
\begin{proof}
(a)$\Rightarrow$(b): the right-hand side of Eq.~\eqref{eq:weyleq} is of the form \eqref{eq:general}.

(b)$\Rightarrow$(a): suppose Eq.~\eqref{eq:general} holds for some $\eta,X,Y$. The right-hand side of Eq.~\eqref{eq:weyleq} is also of the form \eqref{eq:general}, namely a combination 
\begin{equation}
\big[\alpha\,g_{(ea}J_{|b|c)d}+\beta\,g_{b(e}J_{ac)d}\big]_{(bd)}
\end{equation}
with $\alpha=-\beta=2/(D+1)$.

We first show that these coefficients are fixed by requiring
the traces of this combination to agree with those of $\nabla_{(e}W_{a|b|c)d}$. Since $W$ is
trace-free, the only nonvanishing trace of $\nabla_eW_{abcd}$ is the divergence $J_{bcd}$,
which is itself trace-free and antisymmetric in its last pair. Taking the $g^{ea}$ and $g^{eb}$
traces of $\nabla_{(e}W_{a|b|c)d}$ and of the combination, and using tracelessness and the symmetries \eqref{eq:weylsym}, the traces agree if and only if \begin{equation}\label{eq:alphabeta}
\alpha(D+2)+\beta=2\,,\quad 2\alpha+(D+3)\beta=-2\,,
\end{equation}
that is, $\alpha=-\beta=2/(D+1)$. The remaining trace, $g^{bd}$, vanishes on both sides: on the
left by the tracelessness of $W$, and on the right because
$J_{(ace)}=\nabla^fW_{f(ace)}=0$ by the antisymmetry of $W$ in its last pair. All other traces
are related to these by the symmetries.

Now let $E_{eabcd}$ be the difference of the two sides of Eq.~\eqref{eq:weyleq}. By assumption (b), the left-hand side is of the form \eqref{eq:general}, and so is the right-hand side; hence $E$ is of the form \eqref{eq:general}. By the above, all traces of $E$ vanish. However, a tensor of the form \eqref{eq:general} 
is determined by its traces: tensors containing a metric factor and being trace-free are necessarily zero.
Hence $E=0$, which is Eq.~\eqref{eq:weyleq}.

(b)$\Leftrightarrow$(c) is Theorem~\ref{prop:fieldeq}(b),(c), condition (a) being automatic for Riemann symmetries. 

Tracelessness on the screen: $F^b{}_b=W_{ab}{}^{b}{}_{c}l^al^c=0$. Finally, $F$ is symmetric because $W$ is pair-symmetric (Sec.~\ref{sec:symmofQ}).
\end{proof}

In particular, when Eq.~\eqref{eq:weyleq} is read as an instance of Eq.~\eqref{eq:general}, both $\eta$ and $X=Y$ are proportional to the divergence of $W$, 
in analogy with $\xi=\nabla\cdot k/(D-p+1)$ for CKY forms.
As noted above, the decomposition \eqref{eq:general} is not unique; 
with $\eta_{bcd}=\eta_{dcb}$ and $X_{acd}=X_{cad}$,
we have the following remaining gauge freedom:
\begin{equation}\label{eq:Zshift}
\eta_{bcd}\to\eta_{bcd}+g_{bc}U_d+g_{dc}U_b\,,\quad X_{acd}\to X_{acd}-g_{ac}U_d\,,
\end{equation}
and Eq.~\eqref{eq:weyleq} is then Eq.~\eqref{eq:general} in the gauge
\begin{equation}\label{eq:gaugeXxi}
g^{ac}X_{acd}=0\,,\quad\text{or\ equivalently}\quad g^{bc}\eta_{bcd}=0\,.
\end{equation}

\subsection{Riemann-type}
\label{sec:riemann}

We now consider a general tensor with Riemann symmetries. Like the Riemann tensor, it decomposes canonically into a Weyl-type part, a part built from a symmetric ``Schouten-type'' tensor $S$, and, if the first Bianchi identity is not imposed, a 4-form. We show that the field equation \eqref{eq:general} requires the Weyl-type part to be a Weyl-type conformal GKT and the trace-free part of $S$ to be a conformal Killing tensor. The trace of $S$ and the 4-form are unconstrained, but neither contributes to $F$ modulo $l$.

Let $Q_{abcd}$ have Riemann symmetries, $Q_{abcd}=-Q_{bacd}=-Q_{abdc}=Q_{cdab}$. Define
\begin{eqnarray}\label{eq:Wdecomp}
S_{bd}&=&\frac{1}{D-2}\big(\rho_{bd}-\frac{\rho^c{}_c}{2(D-1)}g_{bd}\big)\,,\quad
\rho_{bd}=Q^{a}{}_{bad}\,,
\nonumber\\
W&=&Q-g\owedge S-Q_{[abcd]}\,, \end{eqnarray}
where $g\owedge S$ is the Kulkarni--Nomizu product,\\
$(g\owedge S)_{abcd}=g_{ac}S_{bd}+g_{bd}S_{ac}-g_{ad}S_{bc}-g_{bc}S_{ad}$.
Then $W$ satisfies Eq.~\eqref{eq:weylsym}. Let $s=S^b{}_b$ and $\mathring S=S-\frac sDg$.

If $Q$ is the Riemann tensor itself,\footnote{For example, for the static, spherically symmetric metric $g =-f\,dt^2+f^{-1}dr^2+r^2d\Omega^2$ with $f=1+c\,r^2+m\,r^4$ ($c,m$ constants), the Riemann tensor is a Riemann-type conformal GKT, while the Weyl scalar $\Psi_2\propto m\,r^2$ is not constant, so for $m\neq0$ the metric is not locally symmetric ($\nabla_eR_{abcd}\neq0$).
} $\rho$ is the Ricci tensor, $S$ the Schouten tensor with trace $s=R/[2(D-1)]$, where $R$ is the Ricci scalar, $\mathring S$ the trace-free Ricci tensor divided by $D-2$, $W$ the Weyl tensor, and $\nabla^fW_{fbcd}$ is proportional to the Cotton tensor.

\begin{definition}[Riemann-type conformal GKT]\label{def:riem}
A tensor $Q$ with Riemann symmetries is a \emph{Riemann-type conformal generalized Killing tensor} if
\begin{equation}\label{eq:riemeq}
\begin{aligned}
\nabla_{(e}Q_{a|b|c)d}={}&\frac{1}{D+1}\Big[g_{(ea}J_{|b|c)d}+g_{(ea}J_{|d|c)b}\\
&\qquad-g_{b(e}J_{ac)d}-g_{d(e}J_{ac)b}\Big]\\
&+g_{(ea}\nabla_{c)}S_{bd}-g_{d(e}\nabla_aS_{c)b}\\
&-g_{b(e}\nabla_aS_{c)d}+g_{bd}\,g_{(ea}V_{c)}\,,
\end{aligned}
\end{equation}
with $J_{bcd}=\nabla^fW_{fbcd}$ and $V_c=\frac{2}{D+2}\nabla^f\mathring S_{fc}+\frac1D\nabla_cs$.
\end{definition}

\begin{proposition}\label{prop:riem}
For $Q$ with Riemann symmetries the following are equivalent:
\begin{enumerate}[nosep]
\item[(a)] $Q$ satisfies Eq.~\eqref{eq:riemeq};
\item[(b)] $W$ is a Weyl-type conformal GKT and $\mathring S$ is a conformal Killing tensor
\be \label{eq:CKT}
\nabla_{(e}\mathring S_{ac)}=\tfrac{2}{D+2}\,g_{(ea}\nabla^f\mathring S_{c)f}\,;
\ee 

\item[(c)] $Q$ satisfies Eq.~\eqref{eq:general} for some tensors $\eta,X,Y$;
\item[(d)] for every affinely parametrized null geodesic, $F_{bd}=Q_{abcd}l^al^c$ is transported modulo $l$.
\end{enumerate}
The trace $s$ and the 4-form part $Q_{[abcd]}$ are unconstrained.
\end{proposition}

Thus, a Riemann-type conformal GKT is a Weyl-type conformal GKT, along with a conformal Killing tensor. Since conformal Killing tensors are well studied, the new nontrivial part is entirely encoded in the Weyl-type conformal GKT.

\begin{proof}
The 4-form drops out of $\nabla_{(e}Q_{a|b|c)d}$ because two of its slots are symmetrized. A direct computation gives
\begin{eqnarray}
\nabla_{(e}(g\owedge S)_{a|b|c)d}&=&g_{(ea}\nabla_{c)}S_{bd}+g_{bd}\nabla_{(e}S_{ac)}\nonumber\\
&&-g_{d(e}\nabla_aS_{c)b}-g_{b(e}\nabla_aS_{c)d}\,,\qquad 
\end{eqnarray}
and with $\mathring S$ a conformal Killing tensor, $\nabla_{(e}S_{ac)}=g_{(ea}V_{c)}$ with $V$ as in Def.~\ref{def:riem}. Hence, the decomposition \eqref{eq:Wdecomp} together with \eqref{eq:weyleq} shows that (b) implies (a). 

The right-hand side of Eq.~\eqref{eq:riemeq} is of the form \eqref{eq:general}, so (a) implies (c). 

Let us now show that (c) implies (b). 
Canonically decompose $Q$ as in \eqref{eq:Wdecomp}. Moving the terms of $\nabla_{(e}(g\owedge S)_{a|b|c)d}$ that are already of the form \eqref{eq:general} to the right, (c) reads
\begin{equation}\label{eq:riemsplit}
\nabla_{(e}W_{a|b|c)d}+g_{bd}\,T_{eac}=G_{eabcd}\,,\quad T_{eac}=\nabla_{(e}S_{ac)}\,,
\end{equation}
with $G$ of the form \eqref{eq:general}. Contract with $l^el^al^c$ for null $l$ and project both free slots onto $S_n$. The $G$-terms drop out (they give $g(l,l)$ or terms along $l$). Then take the screen trace. For the first term, it vanishes: since $W_{abcd}l^al^b=0$, it equals the full trace $g^{bd}\nabla_lW_{abcd}l^al^c$, which is zero because $W$ is trace-free. The trace over the $(D-2)$-dimensional screen thus gives $(D-2)\,T(l,l,l)=0$ for all null $l$. 

By Lemma~\ref{lem:nullcone}(i), there is a vector $V$ with $\nabla_{(e}S_{ac)}=g_{(ea}V_{c)}$; its trace-free part is the statement that $\mathring S$ is a conformal Killing tensor. Then $g_{bd}T_{eac}=g_{bd}g_{(ea}V_{c)}$ is itself of the form \eqref{eq:general}, so $W$ satisfies Eq.~\eqref{eq:general} and is a Weyl-type tensor by Prop.~\ref{prop:weylnull}. This proves (b).

Finally, (c)$\Leftrightarrow$(d) is Theorem~\ref{prop:fieldeq}(b),(c), condition (a) being automatic for Riemann symmetries. Modulo $l$,
\begin{equation}
F_{bd}\equiv F^{(W)}_{bd}+\mathring S(l,l)\,g_{bd},
\end{equation}
where $F^{(W)}_{bd}=W_{abcd}l^al^c$, since the 4-form and the trace of $S$ do not contribute on the null cone; the trace-free and trace parts of $\nabla_lF\equiv0$ (mod $l$) are the transport of $F^{(W)}$ and the conservation of $\mathring S(l,l)$.
\end{proof}

\subsection{Skew-type}\label{sec:skew}
The antisymmetric part of $F$ is carried by the tensors of skew type introduced in Sec.~\ref{sec:symmofQ},\footnote{One could also call them \emph{Weierstrass-type}, after Riemann's great rival, since they are in a sense of ``anti-Riemann type''; we resisted this temptation.}
\begin{equation}\label{skewsym}
Q_{abcd}=-Q_{bacd}=-Q_{abdc}=-Q_{cdab}\,.
\end{equation}
We now treat skew-type tensors in parallel with Sec.~\ref{sec:riemann}: we give an algebraic decomposition and the field equation, and prove that the latter is equivalent to screen transport.

Let $Q$ be of skew type. Pair exchange is an even permutation of the four slots, so
$Q_{[abcd]}=0$: there is no 4-form part. The first Bianchi identity cannot be imposed: for tensors antisymmetric in each pair, the cyclic identity $Q_{a[bcd]}=0$
implies pair symmetry, by the same index manipulation as for the Riemann tensor, and pair
symmetry together with pair antisymmetry gives $Q=0$.

As before, let $\rho_{bd}=Q^a{}_{bad}$, now a 2-form; it is the only independent trace. Because $\rho$ is antisymmetric, the Kulkarni--Nomizu product $g\owedge\rho$ is pair-antisymmetric rather than pair-symmetric. It is of skew type, with trace $(D-2)\rho$, so
\begin{equation}\label{skewdec}
Q=\mathring Q+\tfrac1{D-2}\,g\owedge\rho\,,\quad \mathring Q^a{}_{bad}=0\,,
\end{equation}
uniquely.\footnote{One might think about these objects as anti-Weyl and anti-Ricci tensors, differing from the normal ones by (pair) antisymmetry.} For every $l$, $F_{bd}=Q_{abcd}l^al^c$ is antisymmetric and $l^bF_{bd}=0$, so
condition (a) of Theorem~\ref{prop:fieldeq} holds identically. For null $l$,
\begin{equation}\label{skewtrace}
(g\owedge\rho)_{abcd}l^al^c=l_b(\rho\cdot l)_d-(\rho\cdot l)_b\,l_d\equiv0\pmod l .
\end{equation}
The trace part, therefore, does not contribute along null geodesics. Unlike in the
Riemann case, there is no conformal-Killing-tensor summand, and $\rho$ will be unconstrained.

\begin{definition}[Skew-type conformal GKT]\label{def:skew}
A tensor $Q$ of skew type, with trace-free part $\mathring Q$ as in Eq.~\eqref{skewdec} and
divergence $J_{bcd}=\nabla^f\mathring Q_{fbcd}$, is a \emph{skew-type conformal generalized
Killing tensor} if \begin{eqnarray} \label{skeweq}
\nabla_{(e}\mathring Q_{a|b|c)d}&=&\tfrac{1}{(D-1)(D+2)}\Big[
D\,g_{(ea}J_{|b|c)d}-D\,g_{(ea}J_{|d|c)b}\nonumber\\
&&\quad -(D+2)\,g_{b(e}J_{ac)d}+(D+2)\,g_{d(e}J_{ac)b}\ \nonumber\\
&&\quad +2\,g_{(ea}J_{c)bd}\Big]\,.
\end{eqnarray}
\end{definition}

\begin{proposition}\label{prop:skew}
For $Q$ of skew type \eqref{skewsym} the following are equivalent:
\begin{enumerate}[nosep]
\item[(a)] $Q$ satisfies Eq.~\eqref{skeweq};
\item[(b)] $Q$ satisfies Eq.~\eqref{eq:general} for some tensors $\eta,X,Y$, or, equivalently,
$\nabla_{(e}Q_{a|b|c)d}$ is pure trace;
\item[(c)] for every affinely parametrized null geodesic, $F_{bd}=Q_{abcd}l^al^c$ is transported
modulo $l$.
\end{enumerate}
Moreover, $F$ is antisymmetric. The trace $\rho$ is unconstrained.
\end{proposition}
\begin{proof}
Every term of $g\owedge\rho$, and hence of its derivative, contains the metric. So
$\nabla_{(e}Q_{a|b|c)d}$ is pure trace if and only if
$L_{eabcd}:=\nabla_{(e}\mathring Q_{a|b|c)d}$ is, and $\rho$ is therefore left unconstrained.

The two forms of (b) agree. The right-hand side of Eq.~\eqref{eq:general} is pure trace.
Conversely, $\nabla_{(e}Q_{a|b|c)d}$ is antisymmetric in $b,d$, so a pure-trace expression for it
may be antisymmetrized in $b,d$, which removes all terms with $g_{bd}$. In each remaining term
the metric carries one of $e,a,c$, which is the form~\eqref{eq:general}.

(a)$\Rightarrow$(b): the right-hand side of Eq.~\eqref{skeweq} is pure trace.

(b)$\Rightarrow$(a): suppose $L$ is pure trace, and let $E_{eabcd}$ denote the difference of
the two sides of Eq.~\eqref{skeweq}. Both $L$ and the right-hand side of Eq.~\eqref{skeweq}
are pure trace, so $E$ is pure trace. We show that $E$ is also trace-free and therefore zero.
Since $\mathring Q$ is trace-free, every trace of $\nabla_e\mathring Q_{abcd}$ is $J$, up to sign and the order of its indices,
which is itself trace-free and antisymmetric in its last pair. Hence, every trace of $L$ is
linear in $J$, and every pure-trace tensor linear in $J$ with the symmetries of $L$, symmetric in
$(e,a,c)$ and antisymmetric in $(b,d)$, is a combination
\begin{equation}
c_1\big[g_{(ea}J_{|b|c)d}\big]_{[bd]}+c_2\big[g_{b(e}J_{ac)d}\big]_{[bd]}+c_3\,g_{(ea}J_{c)bd}\,.
\end{equation}
Its traces are linear in $J$ as well. Taking all traces of $L$ and of this combination and using the symmetries~\eqref{skewsym} and tracelessness of $\mathring Q$, the traces agree if and only if
\begin{eqnarray}
c_1&=&\frac{2D}{(D-1)(D+2)}\,,\quad c_2=-\frac{2}{D-1}\,,\nonumber\\ c_3&=&\frac{2}{(D-1)(D+2)}\,,
\end{eqnarray}
which give Eq.~\eqref{skeweq} once the antisymmetrization is written out. Thus, $E$ is trace-free, and a tensor that is both pure trace and trace-free vanishes, so $E=0$.

(b)$\Leftrightarrow$(c) is Theorem~\ref{prop:fieldeq}(b),(c), condition (a) holding identically
for skew type. Finally, $F$ is antisymmetric because $Q$ is antisymmetric under pair exchange.
\end{proof}

In $D=4$, the screen is two-dimensional, so the antisymmetric
screen data are multiples of the area form $\varepsilon^S_{bd}=\epsilon_{bdef}n^el^f$, for some auxiliary vector $n$ as above. The area form is transported modulo $l$: differentiating $l\cdot n=-1$ gives $l\cdot\nabla_ln=0$, so
$\nabla_l\varepsilon^S_{bd}=\epsilon_{bdef}(\nabla_ln)^el^f$ vanishes on $l^\perp$, since any four vectors in the three-dimensional space $l^\perp$ are linearly dependent.
We are left with a transported scalar, which leads to the conformal
Killing tensor equation.
Thus, in four dimensions, the skew sector adds nothing beyond conformal Killing tensors; new objects can first appear in $D=5$.

To prove this, note that for trace-free symmetric $K$, the left dual
${*}(g\owedge K)$ is of skew type: it is antisymmetric in each pair and antisymmetric under pair exchange because, in four dimensions, the left and right duals of $g\owedge K$ differ by a sign,
${*}(g\owedge K)=-(g\owedge K){*}$, while pair exchange turns the left dual into the right dual. 
Every trace-free skew-type tensor is of this form for a unique $K$.
Indeed, ${*}(g\owedge K)$ is trace-free because every nontrivial trace contracts one more index of the Levi-Civita tensor with the original product, leading to antisymmetrization in three indices, which vanishes because $g\owedge K$ obeys the first Bianchi identity, since every term of the product contains antisymmetrization over a symmetric tensor.
Both spaces have dimension 9 (skew-type tensors form $\Lambda^2(\Lambda^2)$, of dimension 15, minus the 6-dimensional trace $\rho$);
and the linear map $K\mapsto{*}(g\owedge K)$ is injective, because the dual is inverted up to a sign by another dual and $\owedge$ by taking the trace. We can thus write $\mathring Q={*}(g\owedge K)$.
Since the trace part does not contribute on null rays, the null projection $F$ of $Q$ agrees
modulo $l$ with that of $\mathring Q$, and a direct computation gives
\be
{*}(g\owedge K)_{abcd}\,l^al^c\equiv-K(l,l)\,\varepsilon^S_{bd}\pmod l\,.
\ee 
Transport modulo $l$ is thus the conservation of $K(l,l)$ along null geodesics, Lemma~\ref{lem:nullcone}(i) gives the conformal Killing tensor equation [Eq.~\eqref{eq:CKT} with $\mathring S\to K$], and thence by Prop.~\ref{prop:skew}, (a)$\Leftrightarrow$(c), $Q$ is a skew-type conformal GKT if and only if $K$ is a conformal Killing tensor. 

\subsection{Relation to earlier work}\label{sec:earlier}
The Weyl-type and skew-type equations, Eqs.~\eqref{eq:weyleq} and
\eqref{skeweq}, both state that the trace-free part of
$\nabla_{(e}Q_{a|b|c)d}$ vanishes for a trace-free tensor $Q$, just as the
conformal Killing equation states that the trace-free part of
$\nabla_{(a}K_{bc)}$ vanishes. 

Conditions of this kind have been studied before. In four dimensions,
Eq.~\eqref{eq:weyleq} appeared in~\cite{KMW92} as the tensor form of the valence-4 Killing spinor
equation. Its conformal invariance and the uniqueness of valence-4 Killing
spinors in spacetimes that are not conformally flat were also obtained
there.
Kress \cite{Kress97} generalized this to trace-free symmetric products of $p$-forms in any dimension; for products of two 2-forms, it reduces to Eq.~\eqref{eq:weyleq}.  
He also showed that solutions of his equation yield conserved quantities
along null geodesics, which corresponds to (a)$\Rightarrow$(c) of
Prop.~\ref{prop:weylnull}.\footnote{We became aware of the overlap with~\cite{KMW92, Kress97} while finalizing
this manuscript.} Howe and Lindstr\"om \cite{HoweLindstrom} studied
flat-space versions of both the Weyl-type and skew-type tensors, together
with related invariants for supersymmetric spinning particles.

Here, these tensors are not postulated but follow from a single requirement,
screen transport along every null geodesic. To our knowledge, three things
are new: the converse statement, that such transport implies the field
equations; the resulting classification, including its completeness
(Appendix~\ref{app:skew}); and the skew-type equation in explicit form,
together with its characterization by screen transport.

\section{Basic properties}
\label{sec:props}

\subsection{Conformal invariance}
\label{sec:conformal}

\begin{proposition}\label{prop:conf}
If $Q$ is a Weyl-type, Riemann-type, or skew-type conformal GKT of metric $g$,
then $\hat Q_{abcd}=\Omega^{-6}Q_{abcd}$, i.e.,
\be 
\hat Q^{abcd}=\Omega^2Q^{abcd}\,,
\ee 
is also one of the
same type for the conformally scaled metric $\hat g=\Omega^{-2}g$.
\end{proposition}
\begin{proof}
The algebraic symmetries are preserved, and so is tracelessness for the Weyl type, since
$\hat g^{ac}\hat Q_{abcd}=\Omega^{-4}g^{ac}Q_{abcd}$. Every affinely parametrized null geodesic
of $\hat g$ has tangent $\hat l=\Omega^2l$ for an affinely parametrized null geodesic of $g$ with
tangent $l$, and $\hat F_{bd}=\hat Q_{abcd}\hat l^a\hat l^c=\Omega^{-2}F_{bd}$. By
Lemma~\ref{lem:screen}, $\hat F$ is transported modulo $\hat l$ if and only if $F$ is
transported modulo $l$. The claim follows from the characterizations by screen transport,
Prop.~\ref{prop:weylnull}(c), Prop.~\ref{prop:riem}(d) and Prop.~\ref{prop:skew}(c).
\end{proof}

Alternatively, the claim can be checked directly from the transformation law, using \eqref{ghat} and \eqref{eq:christoffel}. Explicitly, for $\hat Q_{abcd}=e^{w\sigma}Q_{abcd}$ we have:
\begin{align}\label{eq:bad1}
&e^{-w\sigma}\hat\nabla_{(e}\hat Q_{a|b|c)d}-\nabla_{(e}Q_{a|b|c)d}\nonumber\\
&\quad=(w-6)\,\sigma_{(e}Q_{a|b|c)d}-\sigma_b\,Q_{(eac)d}-\sigma_d\,Q_{(a|b|ce)}\nonumber\\
&\qquad +g_{(ea}\sigma^fQ_{|fb|c)d}+g_{(ea}\sigma^fQ_{c)bfd}\nonumber\\
&\qquad+g_{b(e}\sigma^fQ_{a|f|c)d}+g_{d(e}\sigma^fQ_{a|b|c)f}\,.
\end{align}
Evidently, for $w=6$ and tensors antisymmetric in each pair, the first line of the right-hand side vanishes, and the remaining terms are of the form
\eqref{eq:general}, with the metric carrying a symmetrized index; this holds equally with respect
to $\hat g$.
As this check does not use Theorem~\ref{prop:fieldeq}(c), and thus Lemma~\ref{lem:nullcone}(ii), it holds even in lower dimensions.

\subsection{Squares of CKY forms}
\label{sec:squares}

\begin{proposition}\label{prop:squares}
Let $h,k$ be two CKY $p$-forms, $p\ge2$, and let $A$ denote a multi-index of $p-2$ contracted indices. Then
\begin{equation}\label{eq:square}
Q_{abcd}=h_{abA}\,k_{cd}{}^{A}+k_{abA}\,h_{cd}{}^{A}
\end{equation}
has Riemann symmetries and is a Riemann-type conformal GKT. Similarly, the antisymmetrized product
\begin{equation}\label{eq:skewsquare}
Q^-_{abcd}=h_{abA}\,k_{cd}{}^{A}-k_{abA}\,h_{cd}{}^{A}
\end{equation}
has skew-type symmetries \eqref{skewsym} and is a skew-type conformal GKT.
\end{proposition}

\begin{proof}
Using definition \eqref{eq:CKY},  $\nabla_eh_{abA}=\kappa^h_{eabA}+g_{ea}\xi^h_{bA}-g_{eb}\xi^h_{aA}+R^h_{eabA}$,
where $R^h$ collects terms $g_{ea_i}(\dots)$ pairing $e$ with an index of $A$, and symmetrizing over $(e,a,c)$:
the $\kappa$-terms vanish by total antisymmetry; the $R$-terms vanish in the product because,
contracting the metric, $e$ sits in an antisymmetric slot next to an index with which it is symmetrized;
and the $\xi$-terms are of the form \eqref{eq:general} with $X_{acd}=-\xi^h_{aA}k_{cd}{}^{A}$ and $Y_{acb}=-h_{abA}\xi^k_c{}^{A}$
(plus the terms with $h\leftrightarrow k$). Hence $Q$ satisfies Eq.~\eqref{eq:general}, and the claim follows from Prop.~\ref{prop:riem}(c).
$Q^-$ is antisymmetric in each pair, and exchanging the pairs exchanges its two terms, so $Q^-_{cdab}=-Q^-_{abcd}$.
The argument never uses the relative sign of the two terms, so it applies to $Q^-$ with the $h\leftrightarrow k$ terms entering with the opposite sign; the claim then follows from Prop.~\ref{prop:skew}.
\end{proof}

Along a null geodesic, this can be seen directly: 
\be 
F_{bd}=(L_h)_{bA}(L_k)_d{}^{A}+(L_k)_{bA}(L_h)_d{}^{A}\,,
\ee 
with $L_h=l\cdot h$ and $L_k=l\cdot k$. By Eq.~\eqref{eq:Ltransport} and its $p$-form version, each $L$ is a screen form transported modulo $l$, and their $l$-components drop out of the contraction over $A$ because $l\cdot L=0$.
For $Q^-$ the same holds with 
\be 
F_{bd}=(L_h)_{bA}(L_k)_d{}^{A}-(L_k)_{bA}(L_h)_d{}^{A}\,,
\ee 
which for $p=2$ is the screen 2-form $L_h\wedge L_k$.

The conformal weights are consistent: each CKY $p$-form has weight $p+1$, and contracting $p-2$ index pairs gives $\hat Q_{abcd}=\Omega^{-2(p+1)+2(p-2)}Q_{abcd}=\Omega^{-6}Q_{abcd}$.

If $h$ and $k$ are KY, then $\xi^h=\xi^k=0$; hence, $X=Y=0$, and $Q$ is an ordinary GKT with $F$ exactly parallel, as shown in~\cite{GKT}; the same holds for $Q^-$.

In contrast to $Q$, the skew-type product $Q^-$ vanishes for $h=k$, so it requires two different
CKY forms. When $D=2p$, a natural pair is $k$ and its dual.

For a $p$-form $\omega$, $l\cdot{*}\omega=\pm{*}(l\wedge\omega)$. Splitting
$\omega=l\wedge\alpha+n\wedge\beta+l\wedge n\wedge\gamma+\delta$ with
$\alpha,\beta,\gamma,\delta$ forms on $S_n$, one has
$l\cdot\omega\equiv-\beta$ and
${*}(l\wedge\omega)=\pm{*}_S\beta\pm l\wedge{*}_S\delta\equiv\pm{*}_S\beta$
modulo $l$. Hence
\begin{equation}\label{eq:screenduality}
(l\cdot{*}\omega)\big|_S=\pm\,{*}_S\,(l\cdot\omega)\big|_S\,,
\end{equation}
where ${*}_S$ is the Hodge dual on the screen. In $D=4$, for a CKY 2-form $k$
and $h={*}k$, this gives $L_{*k}=\pm{*}_SL_k$, and hence
\begin{eqnarray}
F_{bd}&\equiv&\pm(L_k
\cdot L_k)\,\varepsilon^S_{bd}=\pm K(l,l)\,\varepsilon^S_{bd}\pmod l\,,\nonumber\\
K_{ac}&=&k_{ab}k_c{}^b\,,
\end{eqnarray}
with $K$ the conformal Killing tensor built from $k$. This agrees with the four-dimensional
description of the skew sector in Sec.~\ref{sec:skew}: every skew-type conformal
GKT carries the constant $K(l,l)$ of a conformal Killing tensor $K$.

\subsection{Example: conformal-to-Kerr--NUT--(A)dS spacetimes}
\label{sec:KNdS}

The off-shell Kerr--NUT--(A)dS metrics in $D$ dimensions admit a {\em principal tensor} $h$,
a nondegenerate closed CKY 2-form \cite{LivRev}.
Its wedge powers $h^{\wedge j}$ are closed CKY $2j$-forms,
and their Hodge duals $f^{(j)}={*}h^{\wedge j}$ are KY $(D-2j)$-forms.
In~\cite{GKT}, it was shown that the partially contracted symmetrized squares of the KY forms $f^{(j)}$ are ordinary GKTs.
By Prop.~\ref{prop:squares}, these are now joined by the squares of the closed CKY forms $h^{\wedge j}$,
which are Riemann-type conformal GKTs but not ordinary GKTs.\footnote{Conformal-like GKTs from squares of closed CKY forms, corresponding to \emph{exact} parallel transport along null geodesics in Kerr--NUT--(A)dS, were already constructed in \cite{GKT}.}

In even dimensions $D=2n$, the family also contains pairs of distinct forms of equal rank, $h^{\wedge j}$ and ${*}h^{\wedge(n-j)}$, both of rank $2j$. Their symmetrized and antisymmetrized products~\eqref{eq:square}, \eqref{eq:skewsquare} are Riemann-type and skew-type conformal GKTs. Since one factor is closed CKY but not KY, none of them is an ordinary GKT, so they lie outside the framework of~\cite{GKT}. In odd dimensions, closed CKY and KY members of the family have ranks of different parity, and no skew products arise.

By Prop.~\ref{prop:conf}, the construction carries over to every metric $\hat g=\Omega^{-2}g$ conformal to an off-shell Kerr--NUT--(A)dS metric, also referred to as the {\em conformal-to-Kerr--NUT--(A)dS metric}  \cite{Cynthia}, for which Killing--Yano symmetry is in general lost. Such a metric admits the CKY forms 
\be 
\Omega^{-(2j+1)}h^{\wedge j}\,,\quad  \Omega^{-(D-2j+1)}f^{(j)}\,,
\ee
and the conformal GKTs
\begin{equation}\label{eq:KNdSconf}
\hat Q^{abcd}=\Omega^2Q^{abcd}\,.
\end{equation}
These coincide with the corresponding squares and products of the rescaled CKY forms, by the weight count below Prop.~\ref{prop:squares}. 
For $D=4$, this is the conformal-to-Carter case discussed in Sec.~\ref{sec:4d}.

\section{Four dimensions: valence-4 Killing spinors}
\label{sec:4d}

\subsection{Weyl-type tensors as valence-4 Killing spinors}

In $D=4$ a real tensor with Weyl symmetries obeying the first Bianchi identity (the 4-form part being trivial, Sec.~\ref{sec:weyl}) corresponds to a totally symmetric valence-4 spinor, $\omega_{ABCD}=\omega_{(ABCD)}$, and its conjugate \cite{AksteinerBackdahl},
\begin{equation}
W_{abcd}\leftrightarrow\omega_{ABCD}\,\epsilon_{A'B'}\epsilon_{C'D'}+\text{c.c.}\,.
\end{equation}
For a null ray with tangent vector $l^{AA'}=o^A\bar o^{A'}$, the screen is two-dimensional, and a symmetric trace-free screen tensor is a single complex quantity of spin weight 2,
\begin{equation}
\Phi\equiv \omega_{ABCD}\,o^Ao^Bo^Co^D .
\end{equation}

{\em Killing spinors} of valence $(k,l)$ are totally symmetric spinors $L_{A_1\dots A_k}{}^{A'_1\dots A'_l}$ obeying the twistor-type equation \cite{PenroseRindler,ABBsymmetry}:
\be 
\nabla_{(A}{}^{(A'}L_{A_1\dots A_k)}{}^{A'_1\dots A'_l)}=0\,.
\ee 
For $l=0$ we simply speak of valence-$k$ Killing spinors.

\begin{proposition}\label{prop:4d}
In $D=4$, $W$ is a Weyl-type conformal GKT if and only if $\omega_{ABCD}$ is a valence-4 Killing spinor (cf.~Sec.~6 in~\cite{KMW92})
\begin{equation}\label{eq:killingspinor}
\nabla_{A'(A}\,\omega_{BCDE)}=0\,.
\end{equation}
\end{proposition}

\begin{proof}
Choose a spin frame $(o,\iota)$, $o_A\iota^A=1$, parallel along the null geodesic with
tangent $l=o\bar o$, so that $m=o\bar\iota$ and $\bar m$ form a parallel basis of the screen.
Since the corresponding transported tensor $F^{(W)}$ is symmetric and trace-free on the screen, $F^{(W)}(m,\bar m)=0$, and its
remaining components are $F^{(W)}(m,m)=\Phi$
and its complex
conjugate. Hence $F^{(W)}$ is transported modulo $l$ if and only if $\nabla_l\Phi=0$, i.e., 
\begin{equation}\label{eq:o5}
o^Ao^Bo^Co^Do^E\bar o^{A'}\nabla_{AA'}\omega_{BCDE}=0\,.
\end{equation}

If $W$ is Weyl-type, Eq.~\eqref{eq:o5} holds at each point for all spinors $o$, by Prop.~\ref{prop:weylnull}. Writing $o=(z,w)$, the monomials $z^iw^{5-i}\bar z^j\bar w^{1-j}$ are independent, so the totally symmetrized part of $\nabla_{AA'}\omega_{BCDE}$ vanishes, which is Eq.~\eqref{eq:killingspinor}. Conversely, Eq.~\eqref{eq:o5} involves only this totally symmetrized part, so Eq.~\eqref{eq:killingspinor} implies Eq.~\eqref{eq:o5} for all $o$. Then $F^{(W)}$ is transported modulo $l$ along every null geodesic, and $W$ is a Weyl-type conformal GKT by Prop.~\ref{prop:weylnull}.\footnote{
The spinor statement used in this proof, namely that a valence-$k$ Killing spinor contracted $k$ times with a parallel-propagated $o^A$, $l=o\bar o$, is constant along the null geodesic, is classical \cite{PenroseRindler}:
for $k=2$ it gives the Walker--Penrose constant \cite{WalkerPenrose}, and for $k=4$ it was used, e.g., in~\cite{Tod}.}
\end{proof}

This correspondence is the analogue of the classical one between CKY 2-forms and valence-2 Killing spinors (see Table~\ref{tab:analogy} for a quick reference): a real 2-form $k$ corresponds to 
\be 
k_{ab}\leftrightarrow\kappa_{AB}\epsilon_{A'B'}+\text{c.c.}\,,
\ee 
and the CKY equation is equivalent to the valence-2 Killing spinor equation
\be \nabla_{A'(A}\kappa_{BC)}=0\,.
\ee 
Such spinors underlie the hidden symmetries of type D spacetimes \cite{WalkerPenrose,ABBspin}.
Along a null ray, the screen vector $L=l\cdot k$ corresponds to the spin-weight-1 quantity $L\cdot m=\kappa_{AB}o^Ao^B$ (with $m^{AA'}=o^A\bar\iota^{A'}$). For Weyl-type tensors the spin weight is 2, and the screen datum is $F^{(W)}\leftrightarrow\Phi$; in both cases no self-duality is assumed, the real object being determined by its anti-self-dual part. \begin{table*}[t]
\centering\small
\renewcommand{\arraystretch}{1.35}

\begin{tabular}{lll}
\toprule
 & CKY 2-form $k_{ab}$ & Weyl-type tensor $W_{abcd}$\\
\midrule
Spinor form (real object) & $\kappa_{AB}\,\epsilon_{A'B'}+\text{c.c.}$ & $\omega_{ABCD}\,\epsilon_{A'B'}\epsilon_{C'D'}+\text{c.c.}$\\
Defining equation & $\nabla_{A'(A}\kappa_{BC)}=0$ & $\nabla_{A'(A}\omega_{BCDE)}=0$\\
Null-ray datum & $L=l\cdot k\ \leftrightarrow\ \kappa_{AB}o^Ao^B$ (spin wt.\ 1) & $F^{(W)}\ \leftrightarrow\ \omega_{ABCD}o^Ao^Bo^Co^D$ (spin wt.\ 2)\\
Relation & & $\omega=\kappa\odot\kappa$ \ for \ $W=W(k\otimes k)$\\
\bottomrule
\end{tabular}

\caption{Analogy between CKY 2-forms and Weyl-type conformal GKTs in $D=4$. In both cases the tensor equation states that the trace-free part of the derivative vanishes, which in spinor form is a twistor-type (Killing spinor) equation, and no self-duality is assumed for real objects.}
\label{tab:analogy}
\end{table*}

Similarly, 
valence-$(1,1)$ and valence-$(2,2)$ Killing spinors correspond to conformal Killing vectors and trace-free conformal Killing tensors \cite{ABBsymmetry}. Valence-4 Killing spinors appear, for example, in the characterization of spacetimes whose Weyl spinor is proportional to such a spinor \cite{Tod}.

To summarize, in $D=4$, Eq.~\eqref{eq:weyleq} is the tensorial form of the valence-4
Killing spinor equation \cite{KMW92,BCK97,Kress97}. The Riemann-type definition adds
the conformal Killing tensors, i.e., in $D=4$, the valence-$(2,2)$ Killing
spinors.
Def.~\ref{def:weyl}, and by extension, also the more general equation of Kress \cite{Kress97}, provides a natural higher-dimensional generalization of valence-4 Killing spinors, here characterized by screen transport. (See~\cite{DeSmet,Godazgar,BatistaCunha} for spinor representations of the Weyl tensor in higher dimensions.)

\subsection{Conformal-to-Carter spacetimes} 

Metrics conformal to Carter's off-shell metric (which include the Pleba\'nski--Demia\'nski family \cite{KubiznakKrtous07}) carry a nondegenerate CKY 2-form $k=\Omega^{-3}h$, where $h$ is the principal tensor of the Carter metric and $\Omega$ is the conformal factor of Eq.~\eqref{ghat}. Its anti-self-dual part corresponds to a valence-2 Killing spinor $\kappa_{AB}$, $\nabla_{A'(A}\kappa_{BC)}=0$, and
\begin{equation}
\omega_{ABCD}=(\kappa\odot\kappa)_{ABCD}\equiv\kappa_{(AB}\kappa_{CD)}
\end{equation}
is a valence-4 Killing spinor \cite{ABBsymmetry}. In tensor language, it is the Weyl part of $k\otimes k$ of Prop.~\ref{prop:squares}: $\kappa\odot\kappa$ and $i\,\kappa\odot\kappa$ correspond, up to real constant factors, to $W(k\otimes k)=-W(*k\otimes*k)$ and to the Weyl part of the symmetrized product of $k$ and $*k$, respectively.  Unless the spacetime is conformally flat, every Weyl-type conformal GKT is a linear combination of these two, up to a trivial 4-form:\footnote{
As shown in~\cite{KMW92}, provided the spacetime is not conformally flat, if there exists  
a valence-4 Killing spinor, it is unique up to a constant factor.
This implies that, since $\kappa\odot\kappa$ is a valence-4 Killing spinor in spacetimes with a valence-2 Killing spinor $\kappa$, it is the only one that exists in the spacetime. Using this, the following proposition follows immediately. 
}

\begin{proposition}\label{prop:carter}
Consider a $D=4$ spacetime with nontrivial Weyl spinor $\Psi_{ABCD}$. 
Let $\kappa_{AB}$ be a nonzero valence-2 Killing
spinor, with the corresponding CKY 2-form $k$. Then every valence-4 Killing
spinor is of the form $\omega=c\,\kappa\odot\kappa$ with a complex constant
$c$. Consequently, the Weyl-type conformal GKTs obeying the first Bianchi
identity form a two-dimensional real space, spanned by $W(k\otimes k)$ and the
Weyl part of the symmetrized product of $k$ and $*k$.
\end{proposition}

\begin{proof}
Totally symmetric spinors with $r$ indices are
in one-to-one correspondence with homogeneous polynomials of degree $r$ on
$\mathbb{C}^2$, $\varphi(o)=
\varphi_{A\cdots D}\,o^A\cdots o^D$,
and
symmetrized products of spinors correspond to products of polynomials. In
particular, $\kappa\odot\kappa$ corresponds to $\kappa(o)^2$, and a
symmetrized product of nonzero spinors is nonzero.

Commuting derivatives in the Killing spinor equation
shows that a valence-$r$ Killing spinor $\varphi$ is algebraically
constrained by the Weyl spinor \cite{ABBgeometry},
\begin{equation}\label{eq:KSintegrability}
\Psi_{(ABC}{}^F\varphi_{D\cdots E)F}=0\,.
\end{equation}
Contract this with $r+2$ copies of $o$. Since
$\partial\varphi/\partial o^F=r\,\varphi_{D\cdots EF}\,o^D\cdots o^E$, and
similarly for $\Psi$, Eq.~\eqref{eq:KSintegrability} is equivalent to
\begin{equation}
\frac{\partial\Psi}{\partial o^1}\frac{\partial\varphi}{\partial o^2}
-\frac{\partial\Psi}{\partial o^2}\frac{\partial\varphi}{\partial o^1}=0\,,
\end{equation}
i.e., the gradients of $\Psi(o)$ and $\varphi(o)$ are parallel. By Euler's identity for homogeneous functions, $\varphi^4/\Psi^r$ is then independent of $o$ at every spacetime point where $\Psi_{ABCD}\neq0$. For $\kappa$ ($r=2$) and $\omega$ ($r=4$) this means that, wherever also $\kappa_{AB}\neq0$, both $\kappa\odot\kappa$ and $\omega$ are proportional to $\Psi$ (cf.~\cite{TorresDelCastillo,Jeffryes,Tod}). Hence $\omega=\lambda\,\kappa\odot\kappa$ there with a complex function $\lambda$. 

Since $\kappa\odot\kappa$ is itself a Killing
spinor, the Killing spinor equation for $\omega$ reduces to
$(\nabla_{A'(A}\lambda)\,\kappa_{BC}\kappa_{DE)}=0$. A symmetrized product
vanishes only if one of its factors does, so $\nabla\lambda=0$, and
$\omega=c\,\kappa\odot\kappa$. 

By Prop.~\ref{prop:4d}, the Weyl-type conformal GKTs
obeying the first Bianchi identity correspond to
$c\,\kappa\odot\kappa+\text{c.c.}$ The real and imaginary parts of $c$ give
the two tensors in the statement.
\end{proof}

This complements Theorem~8 in~\cite{ABBsymmetry}, where the factorization $\omega=\kappa\odot\kappa$ is derived under the aligned-matter condition $\Psi_{(ABC}{}^F\Phi_{D)FA'B'}=0$, which is needed there to construct $\kappa$; here $\kappa$ is given, and, as in~\cite{KMW92}, no condition on the Ricci spinor is required.

Thus, in a conformal-to-Carter spacetime that is not conformally flat, every Weyl-type conformal GKT comes from the CKY 2-form $k$. Since a Riemann-type tensor is a Weyl-type tensor plus a conformal Killing tensor (Prop.~\ref{prop:riem}), and in $D=4$ the skew sector carries only conformal Killing tensors (Sec.~\ref{sec:skew}), every conformal GKT of the types considered here then reduces to $k$ and conformal Killing tensors.
In conformally flat spacetimes, by contrast, the valence-4 Killing spinors form a much larger space, isomorphic to the fourth symmetric power of twistor space \cite{KMW92,PenroseRindler}, and are in general not of the above form.

Along null geodesics, since $\kappa_{AB}o^Ao^B$ is, up to normalization, the complex Walker--Penrose constant $K_{\rm WP}$ \cite{WalkerPenrose},
\begin{equation}
\Phi=K_{\rm WP}^2\,.
\end{equation}
The squared modulus $|\Phi|^2=|K_{\rm WP}|^4$ is a function of the Carter constant. The additional content is the phase: for a polarization vector $f$ transported modulo $l$, $F^{(W)}(f,f)$ is conserved and encodes the phase of $K_{\rm WP}^2$, i.e., the gravitational {\em Faraday rotation} of the polarization plane.

Valence-4 Killing spinors, and $\kappa\odot\kappa$ in particular, are well
established in the analysis of test fields on the Kerr spacetime. They appear in
second-order symmetry operators for the Maxwell equation
\cite{KMW92,ABBsymmetry}, in conserved currents for Maxwell fields
\cite{ABBspin}, and in related constructions for linearized gravity
\cite{AAB,AksteinerBackdahl,GrantFlanagan}.

\section{Conserved quantities along null geodesics}
\label{sec:conserved}

Let $Q$ be a Riemann-type or skew-type conformal GKT (more generally, by Cor.~\ref{cor:complete}, any $Q$ whose null projection is transported modulo $l$) and $l$ the tangent of an affinely parametrized null geodesic, so that $F_{bd}=Q_{abcd}l^al^c$ satisfies $l^bF_{bd}=0=F_{bd}l^d$ and $\nabla_lF_{bd}=l_b\alpha_d+\beta_bl_d$.

\begin{lemma}\label{lem:invariants}
$\operatorname{tr}F^n=F_{b_1}{}^{b_2}F_{b_2}{}^{b_3}\cdots F_{b_n}{}^{b_1}$ is exactly conserved for every $n\ge1$.
\end{lemma}
\begin{proof}
For every $F$, $\alpha$ and $\beta$ are screen vectors, cf. the discussion after Def.~\ref{def:screentensor},
so $l\cdot\beta=0=l\cdot\alpha$.  Since the metric is parallel,
\[
\frac{d}{d\lambda}\operatorname{tr}F=g^{bd}\nabla_lF_{bd}=l\cdot\alpha+\beta\cdot l=0 .
\]
For $n\ge2$,
\begin{align*}
\frac{d}{d\lambda}\operatorname{tr}F^n&=n\operatorname{tr}\!\big(F^{n-1}\nabla_lF\big)\\
&=n\Big[(F^{n-1})^{db}l_b\alpha_d+(F^{n-1})^{db}\beta_bl_d\Big]=0,
\end{align*}
because every term contains $F\cdot l=0$.
\end{proof}
Note that the traces do not depend on the representative of the screen tensor: under $F_{bd}\to F_{bd}+l_b\gamma_d+\gamma'_bl_d$ with $\gamma\cdot l=\gamma'\cdot l=0$, every additional term in $\operatorname{tr}F^n$ contains $F\cdot l$, $l\cdot\gamma$, $\gamma'\cdot l$, or $l\cdot l$.

$F_{ab}$ has the following information content:
\begin{itemize}
\item 
{\em Screen invariants.} By Lemma~\ref{lem:invariants}, all eigenvalues of $F$ on the screen are conserved, and by Lemma~\ref{lem:screen}, $\hat F_b{}^d=F_b{}^d$, so they are conformally invariant.
Each $\operatorname{tr}F^n$ is a polynomial of degree $2n$ in $l$ conserved along every null geodesic, i.e.,
it defines a conformal Killing tensor of rank $2n$.
This is unavoidable, since any constant of motion that depends polynomially on $l$ alone is a conformal Killing tensor by definition.
What goes beyond conformal Killing tensors are the \textit{eigendirections} of $F$, which become observable once the
particle carries additional transported data; see the next paragraph.
For a Weyl-type tensor, $\operatorname{tr}F=0$ identically, and the content is in $\operatorname{tr}F^n$, $n\ge2$.
For a skew-type tensor, $F$ is antisymmetric, so the odd traces vanish and the content is in the eigenvalues 
of $F$ on the screen,
of which at most $\lfloor(D-2)/2\rfloor$ are independent; in $D=4$, the only one is $\operatorname{tr}F^2=-2K(l,l)^2$, with $K$ being the conformal Killing tensor of Sec.~\ref{sec:skew}.

\item 
{\em Polarization forms.} The genuinely tensorial content of a
conformal GKT, beyond scalar constants, is the transported tensor itself. For
screen vectors $f_1,f_2$ transported modulo $l$, e.g., polarization vectors,
$F(f_1,f_2)$ is conserved and independent of representatives. In $D=4$, for
example, the polarization plane keeps a fixed angle to the eigendirections of
$F$, which determines the gravitational Faraday rotation of Sec.~\ref{sec:4d}.
The antisymmetric part requires two independent screen vectors or a screen
2-form, such as the spin of a massless particle (Sec.~\ref{sec:spin}).

\end{itemize}

\section{Spinning particles}
\label{sec:spin}

For a test body with spin tensor $S^{ab}$ consider the quantities, linear and quadratic in spin,
\begin{gather}
C_1=Q_{abcd}\,u^au^c\,S^{bd}=F_{bd}\,S^{bd},\label{eq:C1}\\
C_2=Q_{abcd}\,u^au^c\,S^{b}{}_{f}S^{df}=F_{bd}\,S^{b}{}_{f}S^{df}.\label{eq:C}
\end{gather}
Since $S^{bd}$ is antisymmetric and $S^b{}_fS^{df}$ is symmetric in $b,d$, $C_1$ sees only the antisymmetric part of $F$ and $C_2$ only the symmetric part: skew-type tensors enter linearly, Riemann-type tensors quadratically in spin.

\subsection{Massless particles}\label{sec:spinmassless}

We use the pole-dipole Mathisson--Papapetrou--Dixon equations for massless particles with the {\em spin Hall} condition, as in~\cite{SpinHall, AGO}. 
Denoting by a dot the derivative with respect to the worldline parameter $\lambda$, by $t$ the timelike vector field of the spin supplementary condition $S^{ab}t_b=0$, and by $p$ the particle's momentum, the equations of motion read:
\begin{gather}
\dot x^a=p^a+w^a\,,\quad w^a=\frac{S^{ab}\dot t_b}{p\cdot t}=O(S)\,,\nonumber\\
\dot p_a=-\tfrac12R_{abcd}\,\dot x^bS^{cd}=O(S)\,,\nonumber\\
\dot S^{ab}=2p^{[a}\dot x^{b]}=p^aw^b-w^ap^b\,,\label{eq:spinhall}
\end{gather}
together with $S^{ab}p_b=0$ and $p\cdot p=0$ up to $O(S^2)$; both conditions are preserved since $2p\cdot\dot p=-R_{abcd}\,p^aw^bS^{cd}=O(S^2)$ and, with $w\cdot p=O(S^2)$, $\frac{d}{d\lambda}(S^{ab}p_b)=p^a(w\cdot p)-w^a(p\cdot p)+S^{ab}\dot p_b=O(S^2)$. 

In the geometric-optics limit, which corresponds to the leading order in $S$, the particle
follows a null geodesic, $p=l$, with $l_aS^{ab}=0$, and $S\to S+l\wedge v$
($v\perp l$) being a gauge freedom. Since $\dot S$ in Eq.~\eqref{eq:spinhall}
points precisely in
this gauge direction, $S$ is parallel transported modulo $l$.

\begin{proposition}\label{prop:spinnull}
Let $Q$ be a skew-type conformal GKT in the case of $C_1$ and a Riemann-type one in the case of $C_2$, with $u=p$ in Eqs.~\eqref{eq:C1}, \eqref{eq:C}. Along solutions of Eqs.~\eqref{eq:spinhall},
\begin{equation}
\frac{dC_2}{d\lambda}=O(S^3)\,,\quad \frac{dC_1}{d\lambda}=O(S^2)\,.
\end{equation}
Since $C_2=O(S^2)$ and $C_1=O(S)$, they are conserved at leading order. In the geometric-optics limit, they are exactly conserved, gauge invariant, and conformally invariant.
\end{proposition}

\begin{proof}
Write $\Sigma^{bd}=S^b{}_fS^{df}$ for $C_2$ and $\Sigma^{bd}=S^{bd}$ for $C_1$, and $F_{bd}=Q_{abcd}p^ap^c$. For Riemann-type and skew-type tensors $p^bF_{bd}=0=F_{bd}p^d$ holds identically, for every $p$, null or not. Then
\begin{align}
\frac{d}{d\lambda}\big(F_{bd}\Sigma^{bd}\big)=&\:\dot x^e\nabla_eQ_{abcd}\,p^ap^c\Sigma^{bd}+2Q_{abcd}\dot p^ap^c\Sigma^{bd}\nonumber\\&+F_{bd}\dot\Sigma^{bd}\,.
\end{align}
Since $\dot S=p\wedge w$, every term of $F_{bd}\dot\Sigma^{bd}$ contains $F\cdot p=0$ or $S\cdot p=O(S^2)$ and so it vanishes identically for $C_1$ and is $O(S^3)$ for $C_2$. The second term is $O(S)\,\Sigma$, since $\dot p = O(S)$. Finally, in the first term, $\dot x=p+w$; the $w$-part is $O(S)\,\Sigma$, and in the $p$-part the field equation \eqref{eq:general} gives
\begin{align}
p^ep^ap^c\nabla_{(e}Q_{a|b|c)d}=(p\cdot p)\,\eta_{bcd}p^c&+p_b\,X_{acd}p^ap^c\nonumber\\&+p_d\,Y_{acb}p^ap^c \,.
\end{align}
The $\eta$-term is $O(S^2)$, and the $X$- and $Y$-terms contract $p$ with $\Sigma$, giving $S\cdot p=O(S^2)$. Altogether, the derivative is $O(S)\,\Sigma$, i.e., $O(S^2)$ for $C_1$ and $O(S^3)$ for $C_2$.

In the geometric-optics limit, $\dot x=l$, $\dot l=0$, and $l\cdot l=0=l\cdot S$,
so all terms vanish.  Gauge invariance follows from $F\cdot l=0$, $l\cdot S=0$, and $l\cdot l=0$, and conformal invariance follows from Lemma~\ref{lem:screen}, with $\hat S^{ab}=\Omega^2S^{ab}$.
\end{proof}

Going beyond the leading order in spin would
require ``correction terms'', as for the generalized Carter constant in~\cite{AGO},
and the inclusion of quadrupole effects, which can enter at the same order as the
terms neglected here. (See also \cite{Kubiznak:2011ay} for the exact constants in the case of the supersymmetric particle in Kerr--NUT--(A)dS spacetimes.)

In~\cite{AGO}, the authors constructed, in four dimensions, conserved quantities of
massless spinning particles from CKY tensors: a linear invariant $h_{ab}S^{ab}$
for closed $h$, conserved up to $O(S^2)$ if $t$ is parallel along the
trajectory, and a generalized Carter constant $K_{ab}p^ap^b+O(S)$. The linear
invariant is not of the form $C_1$: the skew-type tensor $g\owedge h$ is
invisible on null rays [Eq.~\eqref{skewtrace}], and $h_{ab}S^{ab}$ has degree
zero in $p$. It also depends on the choice of $t$, whereas $C_1$ and $C_2$
are gauge invariant in the geometric-optics limit. Prop.~\ref{prop:spinnull}
adds quadratic-in-spin constants and linear ones from skew-type tensors, valid
in curved spacetimes of any dimension.

The conformal-Killing-tensor part contributes
$\mathring S(p,p)\,S_{bf}S^{bf}$ to $C_2$, a product of known constants; any new
information can only be in the Weyl part. For a skew-type tensor, the trace part
of $Q$ is invisible on null rays, so $C_1$ is determined by $\mathring Q$. In
$D=4$ the screen part of the spin tensor is a multiple of the area form,
$S^{bd}|_S=s\,\varepsilon^{S\,bd}$, where $s=\tfrac12\varepsilon^S_{bd}S^{bd}$ is
invariant under gauge transformations and is the helicity. With
$F\equiv-K(l,l)\,\varepsilon^S$, this gives $C_1=-2s\,K(l,l)$, the helicity
times the constant of the conformal Killing tensor of Sec.~\ref{sec:skew};
similarly, $S^b{}_fS^{df}|_S=s^2g^{bd}|_S$ is pure trace, while $F^{(W)}$ is
trace-free, so the Weyl part does not contribute to $C_2$. 

In summary, in $D=4$ the massless spin carries only the helicity, and $C_1$,
$C_2$ reduce to products of helicity and conformal Killing tensor constants. In $D\geq5$ they are in general not
functions of $l$ alone and constrain the orientation of the spin on the screen;
for instance, for the square of the principal tensor $h$, $F_{bd}=2L_bL_d$, with
$L=l\cdot h$, one finds $C_2=2|S\cdot L|^2$. In $D=4$ this is
$2s^2\,L\cdot L$, whereas in $D\geq5$ it depends on the orientation of the spin
relative to $L$.

\subsection{Massive particles}\label{sec:spinmassive}

For timelike worldlines, conformal GKTs give no constants, just as conformal Killing tensors give none for timelike geodesics. For ordinary GKTs given by Eq.~\eqref{eq:GKT}, $\nabla_{(e}Q_{a|b|c)d}=0$, the quantities
\begin{equation}
C_{1,p}=Q_{abcd}p^ap^cS^{bd}\,,\quad C_{2,p}=Q_{abcd}p^ap^cS^b{}_fS^{df}
\end{equation}
are conserved at leading order in spin along solutions of the Mathisson--Papapetrou--Dixon equations \cite{Mathisson,Papapetrou,Dixon}
with the Tulczyjew condition \cite{Tulczyjew} by an argument similar to that for the massless case.
This holds in any dimension, whether or not $Q$ is built from KY forms.
Whether these quantities remain conserved to higher orders in spin depends on the existence of spin-dependent correction terms,
which are analyzed for the invariants built from KY tensors in~\cite{Rudiger1981,Rudiger1983,CDV,RID}.
A related correspondence between constants linear in spin and mixed-symmetry Killing tensors of rank three 
was found for four-dimensional Ricci-flat spacetimes with a KY tensor in~\cite{CompereDruart}.
What the present classification adds is which sector carries which constant.

Unlike on null rays, the trace part of a skew-type tensor is visible for timelike $u$, and it is what produces the classical linear spin constant. For a closed CKY 2-form $h$, $\nabla_ch_{ab}=g_{ca}\xi_b-g_{cb}\xi_a$, the skew-type tensor $g\owedge h$ is an ordinary GKT. Its projection
\begin{equation}
(g\owedge h)_{abcd}u^au^c=(u\!\cdot\!u)\,h_{bd}+u_b(hu)_d-(hu)_b\,u_d
\end{equation}
is parallel along every geodesic, as follows from the CKY equation \cite{CFK} by direct computation.
Under the Tulczyjew condition, $C_{1,p}=-m^2h_{ab}S^{ab}$ with $m^2\equiv -p\cdot p$,
and for $h={*}Y$ with $Y$ a Killing--Yano 2-form this is the leading term of {\em R\"udiger's linear invariant} \cite{Rudiger1981,Rudiger1983}.
Further ordinary skew-type GKTs are the skew products~\eqref{eq:skewsquare} of two KY forms.
The linear spin constant is thus carried by the skew sector, which Riemann-type tensors cannot see.

In four dimensions, the quadratic quantity of the Riemann sector is not independent: for $Q$ the symmetrized square of a Killing--Yano 2-form $Y$ and $h={*}Y$, one finds at leading order
\begin{equation}\label{eq:CpD4}
C_{2,p}=-\tfrac12\,m^{-2}C_{1,p}^2-K_{ab}p^ap^b\,\operatorname{tr}S^2,\qquad K_{ab}=Y_{ac}Y_b{}^c,
\end{equation}
where $\operatorname{tr}S^2=S^a{}_bS^b{}_a$, consistent with the absence of new constants in $D=4$.

\section{Discussion}
\label{sec:discussion}

We have taken transport on the screen, the conformally invariant notion of transport along null rays,
as the defining principle for conformal GKTs, and obtained a complete classification of rank-four tensors with two velocity slots
whose null projections are screen transported.
Screen transport along all null geodesics is equivalent to a single first-order field equation,
Eq.~\eqref{eq:general} (Theorem~\ref{prop:fieldeq}), 
and the transported tensor splits into its symmetric and antisymmetric parts,
carried by Riemann-type and skew-type conformal GKTs, respectively.
Restricting to these two types loses no generality (Appendix~\ref{app:skew}).
Up to parts that play no role in the transport, a Riemann-type tensor is uniquely a Weyl-type tensor plus a conformal Killing tensor, so the new content of the symmetric sector resides in the Weyl-type tensors, defined by Eq.~\eqref{eq:weyleq}.
All types are conformally invariant; together, they contain the symmetrized and antisymmetrized products of CKY forms and include the conformal GKTs of~\cite{GKT} with Riemann symmetries as the subclass with exact transport.
In particular, every metric conformal to an off-shell Kerr--NUT--(A)dS metric carries such tensors, including skew-type ones in even dimensions.

In four dimensions, the Weyl-type tensors correspond exactly to the valence-4 Killing spinors~\cite{KMW92}.
In spacetimes that are not conformally flat and admit a valence-2 Killing
spinor $\kappa$, or, equivalently, a conformal Killing--Yano 2-form, such as the
conformal-to-Carter class, every Weyl-type tensor corresponds to the
symmetrized product $\kappa\odot\kappa$, up to a complex constant. Furthermore, in four dimensions the skew sector reduces to conformal Killing tensors.

Along null geodesics, the scalar invariants of conformal GKTs built from velocity alone always reduce to conformal Killing tensors, as expected,
whereas the transported tensor itself carries further information, seen by polarization and spin.
For massless spinning particles, skew-type and Riemann-type conformal GKTs give constants linear and quadratic in spin, 
conserved at leading order under the spin Hall dynamics without correction terms.
In $D=4$, these reduce to products of
the helicity and conformal Killing tensor constants; in $D\geq5$, they also
constrain the orientation of the spin. For massive bodies, the skew sector of
ordinary GKTs carries R\"udiger's linear invariant.

Several directions remain open:
\begin{itemize}[nosep]
\item 
\emph{Existence beyond squares.} The most pressing question is which physically well-motivated spacetimes admit Weyl-type conformal GKTs that are not built from conformal Killing--Yano forms. In $D=4$, by Prop.~\ref{prop:carter}, this requires a spacetime that is not conformally flat and has no valence-2 Killing spinor; an example is the algebraically general metric of~\cite{Tod} with a valence-4 Killing spinor that is not a product of lower-valence ones. The higher-dimensional case remains to be explored.

\item \emph{Spinning particles beyond leading order.} Correction terms that would make $C_1$ and $C_2$ conserved to a higher order in
spin, as for the generalized Carter constant of~\cite{AGO} (or \cite{Kubiznak:2011ay} for the supersymmetric particle), remain to be
found, and the role of quadrupole effects is to be determined.

\item \emph{Torsion.} In several supergravity and string-theory black holes, Killing--Yano symmetry exists only for a connection with totally skew-symmetric torsion: the charged black hole of minimal gauged supergravity \cite{CCLP,KKY}, and the Kerr--Sen black hole together with its off-shell generalization to all dimensions \cite{HKWY}. Since skew-symmetric torsion does not change the geodesics, screen transport can equally be defined with respect to the torsionful connection. For the generalized Killing--Yano 3-form of~\cite{KKY}, the projection of its square obeys a Lax equation $\nabla_uF=\frac12[u\cdot T,F]$, so all $\operatorname{tr}F^n$ are ordinary Killing tensors. Formulating conformal GKTs with torsion, and determining how they behave under conformal rescalings of these off-shell metrics, is left for future work.

\item \emph{Higher ranks.} The same principle applies to tensors with more velocity slots or more free indices, e.g., $Q_{a_1\dots a_k b_1\dots b_m}$ contracted $k$ times with $l$.
For trace-free tensors, candidate equations are given in~\cite{Kress97,HoweLindstrom};
their relation to screen transport and to Killing spinors of higher valence remains to be worked out.

\item \emph{Symmetry operators for test field equations.} In $D=4$, a nonzero valence-4 Killing spinor, i.e., a Weyl-type conformal GKT, is exactly what is needed for a second-order symmetry operator of the second kind for the Maxwell equation \cite{KMW92}; see also Theorem 6 in~\cite{ABBsymmetry}. Whether Weyl-, Riemann- and skew-type conformal GKTs generate symmetry operators for the Maxwell equation and linearized gravity in higher dimensions, extending the constructions of~\cite{GrayKubiznak}, deserves study.
\end{itemize}

\begin{acknowledgments}
We would like to thank Pavel Krtou{\v s} for stimulating questions, and Finnian Gray and Vojt{\v e}ch Witzany for comments. 
Parts of this work were carried out with the assistance of Claude (Anthropic), an AI model. All results were checked by the authors, who take full responsibility for the content of this paper. 
C.A., D.Ku., and M.M. acknowledge support from the Czech Science Foundation (GA\v{C}R), Grant No.~27-26474S. C.A. and D.Ku. are also grateful to the Charles University Research Center Grant No.~UNCE24/SCI/016.
\end{acknowledgments}

\appendix
\section{Proof of the null-cone lemma}\label{app:nullcone}
\begin{relemma}{lem:nullcone}[Null-cone lemma]
Let $g$ have Lorentzian signature.
\begin{enumerate}[nosep]
\item[(i)] If a (tensor-valued) polynomial $P(l)$ vanishes for all null $l$, then
$P(l)=g(l,l)\,R(l)$ for a polynomial $R$.
\item[(ii)] Let $D\ge4$ and let $T_{bd}(l)$ be a polynomial in $l$ (further indices are allowed
and play no role). If for every null $l$ there are vectors $q(l),r(l)$ with
$T_{bd}(l)=l_b\,q_d+r_b\,l_d$, then
\begin{equation}\label{eq:nullcone2app}
T_{bd}=l_b\,Q_d+R_b\,l_d+g(l,l)\,S_{bd}\,,
\end{equation}
with $Q$, $R$, $S$ polynomial in $l$.
\end{enumerate}
\end{relemma}

\begin{proof}
(i) It suffices to consider a scalar polynomial, since a tensor-valued one can be treated component by component. Choose an orthonormal frame and write $l=(l^0,\vec l)$, so that $g(l,l)=-(l^0)^2+|\vec l|^2$. Because $g(l,l)$ is quadratic in $l^0$ with constant leading coefficient $-1$, any polynomial can be divided by it in the variable $l^0$, as for polynomials in one variable, with a remainder of degree at most one in $l^0$:
\begin{equation}
P(l)=g(l,l)\,R(l)+A(\vec l)+l^0B(\vec l)\,,
\end{equation}
where $R$, $A$, $B$ are polynomials. For every $\vec l$, both $l^0=|\vec l|$ and $l^0=-|\vec l|$ give null vectors. If $P$ vanishes on the null cone, then
\begin{equation}
A(\vec l)+|\vec l|\,B(\vec l)=0=A(\vec l)-|\vec l|\,B(\vec l)
\end{equation}
for all $\vec l$. Adding and subtracting gives $A(\vec l)=0$ and $|\vec l|B(\vec l)=0$, hence $B(\vec l)=0$ for $\vec l\neq0$ and, by continuity, everywhere. Thus $P=g(l,l)\,R$.

(ii) The important claim is that $Q,R,S$ are polynomials and need no denominators such as
$1/(n\cdot l)$ for an auxiliary vector $n$. Since the hypothesis is preserved under $l\to tl$ and the allowed tensors
$l_bq_d+r_bl_d$ form a linear subspace for each $l$, every homogeneous component of $T$
satisfies it, so we may assume $T$ homogeneous of degree $m$.

\emph{Notation.} For a polynomial tensor $\omega$ antisymmetric in a group of $p$ indices
(other indices are spectators) put
\[
(l\wedge\omega)_{b_0\cdots b_p}=(p+1)\,l_{[b_0}\omega_{b_1\cdots b_p]},\hspace{0.5em}
(\partial\cdot\omega)_{b_2\cdots b_p}=\frac{\partial\omega_{ab_2\cdots b_p}}{\partial l_a}\,.
\]
For $p=0$, $l\wedge\omega=l_a\,\omega$ and $\partial\cdot\omega:=0$. If $\omega$ is homogeneous of degree $m$, then
\begin{equation}\label{eq:division}
\partial\cdot(l\wedge\omega)+l\wedge(\partial\cdot\omega)=(m+D-p)\,\omega \,.
\end{equation}
Indeed, $(p+1)\,l_{[a}\omega_{b_1\cdots b_p]}=l_a\omega_{b_1\cdots b_p}
-p\,l_{[b_1}\omega_{|a|b_2\cdots b_p]}$; applying $\partial/\partial l_a$ to the first term
gives $(D+m)\,\omega$ by Euler's identity $l_a\partial\omega/\partial l_a=m\,\omega$, and to the
second gives $p\,\omega+l\wedge(\partial\cdot\omega)$. Hence:
\begin{quote}
\emph{if $l\wedge\omega=0$ and $m+D-p\neq0$, then $\omega=l\wedge\eta$ with the polynomial
$\eta=\partial\cdot\omega/(m+D-p)$\,.}
\end{quote}
For $p=0$ this is simply: $l_a\omega=0$ implies $\omega=0$. Identity~\eqref{eq:division} is the standard contracting homotopy of the Koszul complex of $l$ (equivalently, the algebraic Poincar\'e lemma in momentum space, with $l\wedge$ in the role of $d$) \cite{Eisenbud,BarnichBrandtHenneaux}.

All tensors below carry two antisymmetric groups, the first containing $b$ and the second
$d$. Write $\lambda_1$, $\lambda_2$ for $l\wedge$ acting on the first and the second group.
Then $\lambda_1^2=\lambda_2^2=0$ and $\lambda_1\lambda_2=\lambda_2\lambda_1$. Each time a
coefficient $m+D-p$ appears below, it is positive for $D\ge4$, or the tensor concerned has
negative degree and is zero.\footnote{The assumption $D\ge4$ cannot be dropped. In $D=3$,
$T_{bd}=\varepsilon_{bde}l^e$ vanishes on $l^\perp\times l^\perp$ for null $l$, since any three
vectors in the two-dimensional space $l^\perp$ are linearly dependent, so it satisfies the
hypothesis. It is not of the form \eqref{eq:nullcone2app}: being linear and antisymmetric, it would
have to equal $l_{[b}c_{d]}$ with $c$ constant, which vanishes at $l\propto c$ (or everywhere, if
$c=0$), whereas $\varepsilon_{bde}l^e\neq0$ for $l\neq0$. In the proof, this is
the case $m=1$ of Step~2(c), where $m+D-4=0$.}

\emph{Step 1.} $W:=\lambda_1\lambda_2T$ vanishes for every null $l$, because
$\lambda_1\lambda_2(l_bq_d+r_bl_d)=0$. By (i), $W=g(l,l)\,U$ with $U$ polynomial of degree $m$.
Moreover $g(l,l)\,\lambda_1U=\lambda_1W=0$; since $g(l,l)$ is a nonzero polynomial,
$\lambda_1U=0$, and likewise $\lambda_2U=0$.

\emph{Step 2: $U=\lambda_1\lambda_2S$ with $S$ polynomial.}
\begin{enumerate}[nosep]
\item[(a)] $\lambda_1U=0$ gives $U=\lambda_1V$.
\item[(b)] $\lambda_1(\lambda_2V)=\lambda_2U=0$ gives $\lambda_2V=\lambda_1Y$, where the first
group of $Y$ is empty.
\item[(c)] $\lambda_1(\lambda_2Y)=\lambda_2\lambda_2V=0$. On an empty group $\lambda_1$ is
multiplication by $l_a$, so $\lambda_2Y=0$ and therefore $Y=\lambda_2Z$. Here $p=3$ and
$\deg Y=m-1$, with coefficient $m+D-4$.
\item[(d)] $V':=V-\lambda_1Z$ still satisfies $\lambda_1V'=U$, and
$\lambda_2V'=\lambda_1Y-\lambda_1\lambda_2Z=0$. Hence $V'=\lambda_2S$ and
$U=\lambda_1\lambda_2S$.
\end{enumerate}

\emph{Step 3.} Put $X:=T-g(l,l)\,S$. Then $\lambda_1\lambda_2X=g\,U-g\,U=0$ \emph{identically}.
The same argument one level lower gives:
\begin{itemize}[nosep]
\item $\lambda_2X=\lambda_1P$;
\item $\lambda_1(\lambda_2P)=\lambda_2\lambda_2X=0$, so $\lambda_2P=0$ and $P=\lambda_2Q$;
\item $\lambda_2(X-\lambda_1Q)=\lambda_1P-\lambda_1\lambda_2Q=0$, so $X-\lambda_1Q=\lambda_2R$.
\end{itemize}
In components, $X_{bd}=l_bQ_d+R_bl_d$, which is \eqref{eq:nullcone2app}.
\end{proof}

\section{Reduction and completeness}\label{app:skew}
We show that the symmetric and antisymmetric sectors of $F$ are carried by Riemann-type and skew-type tensors, respectively, so that restricting to them loses nothing.

\begin{proposition}[Reduction]\label{prop:reduction}
Let $Q$ satisfy condition (a) of Theorem~\ref{prop:fieldeq}, and let $F^\pm$ be the
symmetric and antisymmetric parts of $F_{bd}=Q_{abcd}l^al^c$. There are tensors $R$, with
Riemann symmetries and obeying the first Bianchi identity, and $A$, of skew type, both
constructed linearly and algebraically from $Q$, such that for every null $l$
\begin{equation}\label{eq:reduction}
F^+\equiv F(R),\qquad F^-\equiv F(A)\pmod l\,.
\end{equation}
If $Q$ has Riemann symmetries and obeys the Bianchi identity, then $R=Q$; if $Q$ is of skew
type, then $A=Q$.
\end{proposition}

\begin{proof}
\emph{Construction.} Put
\begin{align}
t_{abcd}:=Q_{(a|b|c)d}\,,\qquad B_{abcd}:=t_{[ab][cd]}\,,\label{eq:Bdef}\\
B^\pm_{abcd}:=\tfrac12\big(B_{abcd}\pm B_{cdab}\big)\,,\label{eq:Bpm}
\end{align}
and
\begin{equation}\label{eq:RAdef}
R:=\tfrac43B^++g\owedge\varphi\,,\quad \varphi_{ac}:=-\tfrac13\mu_{(ac)}\,,\quad A:=2B^-\,,
\end{equation}
where $\mu$ is the tensor of condition (a), uniquely determined by $Q$. We show that
\begin{equation}\label{eq:FB}
F(B^+)\equiv\tfrac34F^++\tfrac14(\mu_{ac}l^al^c)\,g\,,\quad\! F(B^-)\equiv\tfrac12F^-\!\pmod l \,,
\end{equation}
from which Eq.~\eqref{eq:reduction} follows.

\emph{Symmetries.} Let us show that the constructed $R$ and $A$ have the claimed symmetries. $B^+$ has Riemann symmetries and $B^-$ is of skew type, as can be seen by checking that antisymmetry is intact in each pair in \eqref{eq:Bpm}, while $B^+$ is symmetric and $B^-$ antisymmetric under pair exchange.
The term $g\owedge\varphi$ has Riemann symmetries because $\varphi$ is symmetric by construction and by properties of $\owedge$.

For a tensor with the Riemann symmetries, the (first) Bianchi identity is equivalent to vanishing of the completely antisymmetric part.
$B$ is antisymmetric in each pair, and $B_{[abcd]}=t_{[abcd]}=0$ because $t$
is symmetric in two slots. Pair exchange is an even permutation, so $B^+_{[abcd]}=B_{[abcd]}=0$
as well.
The totally antisymmetric part of the ``$\owedge$'' term also vanishes, by symmetry of the metric, which has two indices in every term of the product. Hence $R$ obeys the first Bianchi identity.

For later reference, let us note that since pair exchange transposes the null projection
(Sec.~\ref{sec:symmofQ}), $F(B^\pm)$ are the symmetric and antisymmetric parts of $F(B)$.

\emph{The projection.} Write $t(x,y,z,w)=t_{abcd}x^ay^bz^cw^d$. Then $t$ is symmetric under exchange of its first and third slots, and $t(l,\cdot,l,\cdot)=F$ by definition. Expanding the antisymmetrizations,
\begin{align}\label{eq:FBexp}
4\,B_{abcd}l^al^c&=(t_{abcd}-t_{bacd}-t_{abdc}+t_{badc})l^al^c
\nonumber\\&=:F_{bd}-G_{bd}-G'_{bd}+K_{bd}\,,
\end{align}
with $G_{bd}:=t(b,l,l,d)$, $G'_{bd}:=t(l,b,d,l)$ and $K_{bd}:=t(b,l,d,l)$; $K$ is symmetric by
the symmetry of $t$.

Contracting condition (a) with $l^el^al^c$, the cubics $l^bF_{bd}=t(l,l,l,\cdot)_d$ and
$F_{bd}l^d=t(l,\cdot,l,l)_b$ are
\begin{equation}\label{eq:lF}
l^bF_{bd}=g(l,l)\,\mu_{cd}l^c\,,\quad F_{bd}l^d=g(l,l)\,\mu'_{cb}l^c\,.
\end{equation}

Differentiating the first identity with respect to
$l^b$ and setting $g(l,l)=0$, we get
\begin{equation}
    F_{bd} + 2G_{bd} = 2 l_b\, \mu_{cd}l^c \equiv 0 \pmod l \,.
\end{equation}
The second identity, differentiated with respect to $l^d$, gives in the same way  $F_{bd}+2G'_{bd}\equiv0 \pmod{l}$.
So both
\begin{equation}\label{eq:GGprime}
G\equiv-\tfrac12F,\qquad G'\equiv-\tfrac12F\pmod l .
\end{equation}

To determine $K$, differentiate $q(l):=t(l,l,l,l)=l^dl^bF_{bd}=g(l,l)\,r(l)$, with
$r:=\mu_{(dc)}l^dl^c$, twice, with respect to $l^b$ and $l^d$, and set $g(l,l)=0$. Denoting $X_d:=\mu_{(dc)}l^c$, this gives
\begin{align*}
K_{(bd)}+F_{(bd)}+2G_{(bd)}+2G'_{(bd)}&= g_{bd}\,r+ 4\,l_{(b}X_{d)}\\
&\equiv  g_{bd}\, r \pmod l \,.
\end{align*}
By Eq.~\eqref{eq:GGprime} and using that $K$ is symmetric, $K\equiv F^++r\,g$ modulo $l$.
Inserting this and Eq.~\eqref{eq:GGprime} into Eq.~\eqref{eq:FBexp},
\begin{equation*}
F(B)\equiv\tfrac14\big(2F+F^++r\,g\big)=\tfrac34F^++\tfrac12F^-+\tfrac14\,r\,g\pmod l\,,
\end{equation*}
whose symmetric and antisymmetric parts are Eq.~\eqref{eq:FB}.
Finally, for null $l$, $(g\owedge\varphi)_{abcd}l^al^c=g(l,l)\,\varphi_{bd}+\varphi(l,l)\,g_{bd}-l_d(\varphi \cdot l)_b-l_b(\varphi \cdot l)_d
\equiv\varphi(l,l)\,g_{bd}=-\tfrac13r\,g_{bd}$, which cancels the trace term in
$F(\tfrac43B^+)\equiv F^++\tfrac13r\,g$. This gives $F(R)\equiv F^+$ and $F(A)\equiv F^-$, hence
$F(Q)\equiv F(R)+F(A)$.

\emph{Recovering $Q$.} If $Q$ has Riemann symmetries and obeys the Bianchi identity, then
$l^bF_{bd}=0$ identically, so $\mu=0$ and $\varphi=0$. Moreover
$t_{abcd}=\tfrac12(Q_{abcd}+Q_{cbad})$, and
\begin{equation*}
t_{abcd}-t_{bacd}=\tfrac12\big(2Q_{abcd}+Q_{cbad}+Q_{cadb}\big)=\tfrac32Q_{abcd}\,,
\end{equation*}
using the Bianchi identity $Q_{cbad}+Q_{cadb}=-Q_{cdba}=Q_{abcd}$. This is antisymmetric in $(c,d)$, so
$B=\tfrac34Q=B^+$ and $R=Q$.

If $Q$ is of skew type, explicit expansion gives
\begin{align*}
4\,B_{abcd}&=2Q_{abcd}+\tfrac12\big(Q_{cbad}+Q_{dabc}\big)\\
&\quad-\tfrac12\big(Q_{cabd}+Q_{dbac}\big)=2Q_{abcd}\,,
\end{align*}
both brackets vanishing by Eq.~\eqref{skewsym}. Hence $B=\tfrac12Q=B^-$ and $A=Q$.
\end{proof}

\begin{corollary}[Completeness]\label{cor:complete}
Let $Q$ satisfy condition (a) of Theorem~\ref{prop:fieldeq}, and let $R$, $A$ be as in Prop.~\ref{prop:reduction}. Then $F_{bd}=Q_{abcd}l^al^c$ is transported modulo $l$ along every affinely parametrized null geodesic if and only if $R$ is a Riemann-type and $A$ a skew-type conformal GKT.
\end{corollary}
\begin{proof}
Transport modulo $l$ depends only on the class of $F$ modulo $l$, since adding
$l_b\gamma_d+\gamma'_bl_d$ changes $\nabla_lF$ only by terms along $l$. By
Sec.~\ref{sec:symmofQ}, $F$ is transported if and only if $F^+$ and $F^-$ are, and by
Prop.~\ref{prop:reduction} these agree modulo $l$ with $F(R)$ and $F(A)$. The claim follows
from Props.~\ref{prop:riem}, (a)$\Leftrightarrow$(d), and~\ref{prop:skew},
(a)$\Leftrightarrow$(c).
\end{proof}


\begin{thebibliography}{54}

\bibitem{Cariglia:2014ysa}
M.~Cariglia, Hidden symmetries of dynamics in classical and quantum physics, Rev. Mod. Phys. \textbf{86}, 1283 (2014), \href{https://arxiv.org/abs/1411.1262}{arXiv:1411.1262}.

\bibitem{LivRev}
V.~Frolov, P.~Krtou{\v{s}}, and D.~Kubiz{\v{n}}{\'a}k, Black holes, hidden symmetries, and complete integrability, Living Rev. Relativ. \textbf{20}, 6 (2017).

\bibitem{marck1983solution}
J.-A.~Marck, Solution to the equations of parallel transport in {Kerr} geometry; tidal tensor, Proc. R. Soc. Lond. A \textbf{385}, 431 (1983).

\bibitem{CFK}
P.~Connell, V.~P.~Frolov, and D.~Kubiz{\v{n}}{\'a}k, Solving parallel transport equations in the higher-dimensional {Kerr--NUT--(A)dS} spacetimes, Phys. Rev. D \textbf{78}, 024042 (2008).

\bibitem{WalkerPenrose}
M.~Walker and R.~Penrose, On quadratic first integrals of the geodesic equations for type $\{2{,}2\}$ spacetimes, Commun. Math. Phys. \textbf{18}, 265 (1970).

\bibitem{connors1980polarization}
P.~A.~Connors, T.~Piran, and R.~F.~Stark, Polarization features of {X}-ray radiation emitted near black holes, Astrophys. J. \textbf{235}, 224 (1980).

\bibitem{marck1983parallel}
J.-A.~Marck, Parallel-tetrad on null geodesics in {Kerr--Newman} space-time, Phys. Lett. A \textbf{97}, 140 (1983).

\bibitem{Kubiznak:2008zs}
D.~Kubiz{\v{n}}{\'a}k, V.~P.~Frolov, P.~Krtou{\v{s}}, and P.~Connell, Parallel-propagated frame along null geodesics in higher-dimensional black hole spacetimes, Phys. Rev. D \textbf{79}, 024018 (2009), \href{https://arxiv.org/abs/0811.0012}{arXiv:0811.0012}.

\bibitem{Rudiger1981}
R.~R{\"u}diger, Conserved quantities of spinning test particles in general relativity. {I}, Proc. R. Soc. Lond. A \textbf{375}, 185 (1981).

\bibitem{Rudiger1983}
R.~R{\"u}diger, Conserved quantities of spinning test particles in general relativity. {II}, Proc. R. Soc. Lond. A \textbf{385}, 229 (1983).

\bibitem{Skoupy:2024uan}
V.~Skoup{\'y} and V.~Witzany, Analytic solution for the motion of spinning particles in {Kerr} spacetime, Phys. Rev. Lett. \textbf{134}, 171401 (2025), \href{https://arxiv.org/abs/2411.16855}{arXiv:2411.16855}.

\bibitem{Witzany:2026eqc}
V.~Witzany and V.~Skoup{\'y}, Separability of the motion of spinning test particles in curved space-time, Phys. Rev. Lett. \textbf{137}, 251401 (2026), \href{https://arxiv.org/abs/2606.25792}{arXiv:2606.25792}.

\bibitem{SpinHall}
M.~A.~Oancea, J.~Joudioux, I.~Y.~Dodin, D.~E.~Ruiz, C.~F.~Paganini, and L.~Andersson, Gravitational spin {Hall} effect of light, Phys. Rev. D \textbf{102}, 024075 (2020).

\bibitem{AGO}
L.~Andersson, F.~Gray, and M.~A.~Oancea, Conserved quantities and integrability for massless spinning particles in general relativity, Phys. Rev. D \textbf{113}, 064061 (2026), \href{https://arxiv.org/abs/2512.07677}{arXiv:2512.07677}.

\bibitem{collinson2000generalized}
C.~D.~Collinson and L.~Howarth, Generalized {Killing} tensors, Gen. Relativ. Gravit. \textbf{32}, 1767 (2000).

\bibitem{GKT}
C.~Arias, D.~Kop{\v{c}}an, D.~Kubiz{\v{n}}{\'a}k, and M.~Mili{\v{c}}ka, Generalized conformal {Killing} tensors, Phys. Rev. D \textbf{114}, 124005 (2026), \href{https://arxiv.org/abs/2607.18871}{arXiv:2607.18871}.

\bibitem{Sachs}
R.~K.~Sachs, Gravitational waves in general relativity {VI}: The outgoing radiation condition, Proc. R. Soc. Lond. A \textbf{264}, 309 (1961).

\bibitem{Perlick}
V.~Perlick, Gravitational lensing from a spacetime perspective, Living Rev. Relativ. \textbf{7}, 9 (2004).

\bibitem{KMW92}
E.~G.~Kalnins, R.~G.~McLenaghan, and G.~C.~Williams, Symmetry operators for {Maxwell's} equations on curved space-time, Proc. R. Soc. Lond. A \textbf{439}, 103 (1992).

\bibitem{BCK97}
I.~M.~Benn, P.~Charlton, and J.~Kress, Debye potentials for {Maxwell} and {Dirac} fields from a generalization of the {Killing--Yano} equation, J. Math. Phys. \textbf{38}, 4504 (1997), \href{https://arxiv.org/abs/gr-qc/9610037}{arXiv:gr-qc/9610037}.

\bibitem{Kress97}
J.~M.~Kress, \emph{Generalised Conformal {Killing--Yano} Tensors: Applications to Electrodynamics}, Ph.D.\ thesis, University of Newcastle, Australia (1997).

\bibitem{HoweLindstrom}
P.~S.~Howe and U.~Lindstr{\"o}m, Some remarks on (super)conformal {Killing--Yano} tensors, J. High Energy Phys. \textbf{11} (2018), 049, \href{https://arxiv.org/abs/1808.00583}{arXiv:1808.00583}.

\bibitem{Wald}
R.~M.~Wald, \emph{General Relativity} (University of Chicago Press, Chicago, 1984) sec.~9.2.

\bibitem{DuggalBejancu}
K.~L.~Duggal and A.~Bejancu, \emph{Lightlike Submanifolds of Semi-{Riemannian} Manifolds and Applications} (Kluwer, Dordrecht, 1996).

\bibitem{MTW}
C.~W.~Misner, K.~S.~Thorne, and J.~A.~Wheeler, \emph{Gravitation} (W. H. Freeman, San Francisco, 1973) sec.~22.5.

\bibitem{Cynthia}
C.~Arias and D.~Kubiz{\v{n}}{\'a}k, Geometrically preferred conformal-to-{Kerr--NUT--AdS} spacetimes (2026), in preparation.

\bibitem{AksteinerBackdahl}
S.~Aksteiner and T.~B{\"a}ckdahl, Symmetries of linearized gravity from adjoint operators, J. Math. Phys. \textbf{60}, 082501 (2019), \href{https://arxiv.org/abs/1609.04584}{arXiv:1609.04584}.

\bibitem{PenroseRindler}
R.~Penrose and W.~Rindler, \emph{Spinors and Space-Time}, Vol.~2 (Cambridge University Press, Cambridge, 1986).

\bibitem{ABBsymmetry}
L.~Andersson, T.~B{\"a}ckdahl, and P.~Blue, Second order symmetry operators, Class. Quantum Grav. \textbf{31}, 135015 (2014), \href{https://arxiv.org/abs/1402.6252}{arXiv:1402.6252}.

\bibitem{Tod}
P.~Tod, Spacetimes with all {Penrose} limits diagonalisable, Class. Quantum Grav. \textbf{37}, 075021 (2020), \href{https://arxiv.org/abs/1909.07756}{arXiv:1909.07756}.

\bibitem{ABBspin}
L.~Andersson, T.~B{\"a}ckdahl, and P.~Blue, Spin geometry and conservation laws in the {Kerr} spacetime, in \emph{One Hundred Years of General Relativity}, edited by L.~Bieri and S.-T.~Yau (International Press, Boston, 2015) pp.~183--226, \href{https://arxiv.org/abs/1504.02069}{arXiv:1504.02069}.

\bibitem{DeSmet}
P.-J.~De Smet, Black holes on cylinders are not algebraically special, Class. Quantum Grav. \textbf{19}, 4877 (2002), \href{https://arxiv.org/abs/hep-th/0206106}{arXiv:hep-th/0206106}.

\bibitem{Godazgar}
M.~Godazgar, Spinor classification of the {Weyl} tensor in five dimensions, Class. Quantum Grav. \textbf{27}, 245013 (2010), \href{https://arxiv.org/abs/1008.2955}{arXiv:1008.2955}.

\bibitem{BatistaCunha}
C.~Batista and B.~Carneiro da Cunha, Spinors and the {Weyl} tensor classification in six dimensions, J. Math. Phys. \textbf{54}, 052502 (2013), \href{https://arxiv.org/abs/1212.2689}{arXiv:1212.2689}.

\bibitem{KubiznakKrtous07}
D.~Kubiz{\v{n}}{\'a}k and P.~Krtou{\v{s}}, On conformal {Killing--Yano} tensors for {Pleba{\'n}ski--Demia{\'n}ski} family of solutions, Phys. Rev. D \textbf{76}, 084036 (2007), \href{https://arxiv.org/abs/0707.0409}{arXiv:0707.0409}.

\bibitem{ABBgeometry}
L.~Andersson, T.~B{\"a}ckdahl, and P.~Blue, Geometry of black hole spacetimes, in \emph{Asymptotic Analysis in General Relativity}, London Mathematical Society Lecture Note Series, Vol.~443, edited by T.~Daud{\'e}, D.~H{\"a}fner, and J.-P.~Nicolas (Cambridge University Press, Cambridge, 2018) pp.~9--85, \href{https://arxiv.org/abs/1610.03540}{arXiv:1610.03540}.

\bibitem{TorresDelCastillo}
G.~F.~Torres del Castillo, A note on {$D(k,0)$} {Killing} spinors, Commun. Math. Phys. \textbf{92}, 485 (1984).

\bibitem{Jeffryes}
B.~P.~Jeffryes, Space-times with two-index {Killing} spinors, Proc. R. Soc. Lond. A \textbf{392}, 323 (1984).

\bibitem{AAB}
S.~Aksteiner, L.~Andersson, and T.~B{\"a}ckdahl, New identities for linearized gravity on the {Kerr} spacetime, Phys. Rev. D \textbf{99}, 044043 (2019), \href{https://arxiv.org/abs/1601.06084}{arXiv:1601.06084}.

\bibitem{GrantFlanagan}
A.~M.~Grant and {\'E}.~{\'E}.~Flanagan, A class of conserved currents for linearized gravity in the {Kerr} spacetime, Class. Quantum Grav. \textbf{38}, 055004 (2021), \href{https://arxiv.org/abs/2005.04547}{arXiv:2005.04547}.

\bibitem{Kubiznak:2011ay}
D.~Kubiz{\v{n}}{\'a}k and M.~Cariglia, On integrability of spinning particle motion in higher-dimensional black hole spacetimes, Phys. Rev. Lett. \textbf{108}, 051104 (2012), \href{https://arxiv.org/abs/1110.0495}{arXiv:1110.0495}.

\bibitem{Mathisson}
M.~Mathisson, Neue {Mechanik} materieller {Systeme}, Acta Phys. Pol. \textbf{6}, 163 (1937).

\bibitem{Papapetrou}
A.~Papapetrou, Spinning test-particles in general relativity. {I}, Proc. R. Soc. Lond. A \textbf{209}, 248 (1951).

\bibitem{Dixon}
W.~G.~Dixon, Dynamics of extended bodies in general relativity. {I}. {Momentum} and angular momentum, Proc. R. Soc. Lond. A \textbf{314}, 499 (1970).

\bibitem{Tulczyjew}
W.~Tulczyjew, Motion of multipole particles in general relativity theory, Acta Phys. Pol. \textbf{18}, 393 (1959).

\bibitem{CDV}
G.~Comp{\`e}re, A.~Druart, and J.~Vines, Generalized {Carter} constant for quadrupolar test bodies in {Kerr} spacetime, SciPost Phys. \textbf{15}, 226 (2023), \href{https://arxiv.org/abs/2302.14549}{arXiv:2302.14549}.

\bibitem{RID}
P.~Ramond, S.~Isoyama, and A.~Druart, Symplectic mechanics of relativistic spinning compact bodies. {III}. {Quadratic-in-spin} integrability in {Type-D} {Einstein} spacetimes: persistence and breakdown (2026), \href{https://arxiv.org/abs/2601.06416}{arXiv:2601.06416}.

\bibitem{CompereDruart}
G.~Comp{\`e}re and A.~Druart, Complete set of quasi-conserved quantities for spinning particles around {Kerr}, SciPost Phys. \textbf{12}, 012 (2022), \href{https://arxiv.org/abs/2105.12454}{arXiv:2105.12454}.

\bibitem{CCLP}
Z.-W.~Chong, M.~Cveti{\v{c}}, H.~L{\"u}, and C.~N.~Pope, General non-extremal rotating black holes in minimal five-dimensional gauged supergravity, Phys. Rev. Lett. \textbf{95}, 161301 (2005).

\bibitem{KKY}
D.~Kubiz{\v{n}}{\'a}k, H.~K.~Kunduri, and Y.~Yasui, Generalized {Killing--Yano} equations in {$D=5$} gauged supergravity, Phys. Lett. B \textbf{678}, 240 (2009), \href{https://arxiv.org/abs/0905.0722}{arXiv:0905.0722}.

\bibitem{HKWY}
T.~Houri, D.~Kubiz{\v{n}}{\'a}k, C.~M.~Warnick, and Y.~Yasui, Generalized hidden symmetries and the {Kerr--Sen} black hole, J. High Energy Phys. \textbf{07} (2010), 055, \href{https://arxiv.org/abs/1004.1032}{arXiv:1004.1032}.

\bibitem{GrayKubiznak}
F.~Gray and D.~Kubiz{\v{n}}{\'a}k, Homogeneous symmetry operators in {Kerr--NUT--AdS} spacetimes, Phys. Rev. D \textbf{109}, 084027 (2024), \href{https://arxiv.org/abs/2401.03553}{arXiv:2401.03553}.

\bibitem{Eisenbud}
D.~Eisenbud, \emph{Commutative Algebra with a View Toward Algebraic Geometry}, Graduate Texts in Mathematics, Vol.~150 (Springer, New York, 1995) ch.~17.

\bibitem{BarnichBrandtHenneaux}
G.~Barnich, F.~Brandt, and M.~Henneaux, Local {BRST} cohomology in gauge theories, Phys. Rep. \textbf{338}, 439 (2000), \href{https://arxiv.org/abs/hep-th/0002245}{arXiv:hep-th/0002245}.

\end{thebibliography}
\end{document}